\documentclass[aps,prl,twocolumn,superscriptaddress,nofootinbib,floatfix]{revtex4-2}

\usepackage{amsmath}
\usepackage{amssymb}
\usepackage{graphicx}
\usepackage{xcolor}
\usepackage{placeins}

\usepackage{xspace}
\usepackage{siunitx}
\usepackage{hyperref}
\usepackage[nameinlink]{cleveref}
\usepackage{appendix}
\usepackage{xifthen}
\usepackage{longtable}
\usepackage{tikz}
\usetikzlibrary{positioning,arrows.meta,fit,calc}
\usepackage{algpseudocode}
\newcounter{suppalg}\renewcommand{\thesuppalg}{\arabic{suppalg}}
\newenvironment{suppalgorithm}[2]{\begin{figure}[htbp]\refstepcounter{suppalg}\label{#2}%
		\noindent\rule{\linewidth}{0.8pt}\par\noindent\textbf{Algorithm \thesuppalg}\ \ #1\par\vspace{-0.6ex}\noindent\rule{\linewidth}{0.4pt}\par}%
	{\par\vspace{-1ex}\noindent\rule{\linewidth}{0.8pt}\end{figure}}

\hypersetup{
	colorlinks,
	linkcolor={red!75!black},
	citecolor={blue!75!black},
	urlcolor={blue!75!black}
}

\newcommand{\id}{1\!\!1}    

\begin{document}
	
	\title{Flow-assisted controlled transport (FACT): generative sampling \\with differentiable paths}
	
	\author{Gert Aarts}
	\email{gert.aarts@uni-bielefeld.de}
	\affiliation{Faculty of Physics, Bielefeld University, D-33615 Bielefeld, Germany}
	
	\author{Renzo Kapust}
	\email{kapust@thphys.uni-heidelberg.de}
	\affiliation{Institut f\"ur Theoretische Physik, Universit\"at Heidelberg, Philosophenweg 16, 69120 Heidelberg, Germany}
	
	\author{Jan M. Pawlowski}
	\email{J.Pawlowski@thphys.uni-heidelberg.de}
	\affiliation{Institut f\"ur Theoretische Physik, Universit\"at Heidelberg, Philosophenweg 16, 69120 Heidelberg, Germany}
	\affiliation{ExtreMe Matter Institute EMMI, GSI, Planckstr.~1, 64291 Darmstadt, Germany}
	
	\author{Rishabh Thakkar}
	\email{rishabht@cuhk.edu.cn}
	\affiliation{School of Science and Engineering, The Chinese University of Hong Kong, Shenzhen (CUHK-Shenzhen), Guangdong, Shenzhen, 518172, China}
	
	\author{Kai Zhou}
	\email{zhoukai@cuhk.edu.cn}
	\affiliation{School of Science and Engineering, The Chinese University of Hong Kong, Shenzhen (CUHK-Shenzhen), Guangdong, Shenzhen, 518172, China}
	\affiliation{School of Artificial Intelligence, The Chinese University of Hong Kong, Shenzhen (CUHK-Shenzhen), Guangdong, 518172, China}
	
	\begin{abstract}
		We propose flow-assisted controlled transport (FACT), a learned nonequilibrium sampler moving configurations in lattice field theory along a schedule in action parameters.  The path weights are differentiable in these parameters, giving derivatives of observables along the entire schedule. 
		No pre-acquired training data are needed.
		Each step combines a stochastic move and a flow, which reduce different components of the weight variance and provide independent handles on the effective sample size. We test FACT in two-dimensional SU(2) and SU(3) gauge theory and show consistent estimates of observables.
	\end{abstract}
	
	\maketitle
	
	The standard approach to address the physics of strongly interacting systems is to sample the underlying theory along a path in parameter space. In lattice field theory, the coupling and quark masses set the lattice spacing and the physical point, so controlled continuum and chiral extrapolations require ensembles at a sequence of couplings and masses \cite{Gattringer:2010zz}. In statistical systems, locating a phase transition requires sampling across temperature or an external field, with derivatives of the free energy signaling the phase transition \cite{Huang1987,Carrasquilla_2017}.
	As correlations grow, Markov chains slow down dramatically, complicating the simulation for relevant parts of the parameter space~\cite{schaefer2011critical}. 
	A challenge is therefore to devise a formulation that samples many values of action or external parameters {\em in one go} while maintaining exactness. 
	
	Recent years have seen substantial progress in this area, combining nonequilibrium relations due to Crooks and Jarzynski with machine-learned samplers \cite{jarzynski1997nonequilibrium,crooks1999entropy,noe2019boltzmann,vargas2024controlled,chen2025sequential,Zhou:2023pti}.
	In lattice field theory, this has resulted in stochastic normalizing flows (SNFs) \cite{wu2020stochastic}, which combine normalizing flows with nonequilibrium Monte Carlo, and applications to SU(3) gauge theory in four-dimensional spacetime have been successful \cite{caselle2022stochastic,bulgarelli2025stochastic,bonanno2026scaling}.
	In two-dimensional (non)abelian gauge theories, diffusion models
	\cite{sohldickstein2015deepunsupervisedlearningusing, song2020generativemodelingestimatinggradients}
	trained at one value of the coupling have been able to generalize in the coupling using score scaling \cite{zhu2026physics,aarts2026equivariant,aarts2026foundations}, exploiting the relation with stochastic quantization \cite{wang2024diffusion}.
	Diffusion models can be extended to include sequential and annealed sampling~\cite{yallup2025sequential,sexty2026accurate,kanwar2026annealed}. 
	Physics-informed kernels (PIKs) compute transport maps along pre-set action paths and achieve independent and constructive corrections of all transport steps~\cite{ihssen2025generative,ihssen2026sign,fukushima2026fermionic}.
	Learned samplers therefore offer a promising alternative route. 
	
	In this Letter we introduce the flow-assisted controlled transport (FACT) sampler. It describes a nonequilibrium path sampling method for any target with a differentiable action (or log-density), along a predetermined parameter schedule.
	It combines ideas from annealing \cite{kirkpatrick1983optimization}, stochastic path samplers \cite{sps2026} and PIKs, as well as normalizing flows \cite{albergo2019flow,kanwar2020equivariance,boyda2021sampling,abbott2023aspects}, and does not rely on training data.  
	Here, we test the approach in two-dimensional SU(2) and SU(3) lattice gauge theory, in which the free energy and Wilson loops, and their derivatives with respect to the inverse coupling $\beta$, are known exactly in a finite volume \cite{migdal1975recursion,drouffe1983strong,rusakov1990loop}. 
	
\begin{figure}[!tbp]
		\centering
		\includegraphics[width=\columnwidth]{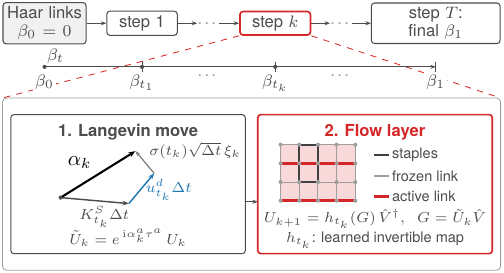}
		\caption{Overview of flow-assisted controlled transport (FACT). Gauge links  evolve in $T$ steps along $\beta_t = t\beta_1$, $t\in[0,1]$. Each step has (1) a learned Langevin move, in which each link is updated stochastically with the increment $\alpha_k$ of Eq.~\eqref{eq:incr};
			and
			(2) a deterministic flow layer, which moves the active links with a learned invertible map $h_{t_k}$, given their two frozen staples. 
		}
		\label{fig:1}
	\end{figure}

	In our approach, the coupling $\beta_t$ of the Wilson action (see Eq.~\eqref{eq:wilson_action} below) is made time dependent, with $t\in[0,1]$, and raised in $T$ steps along a chosen time (or coupling) schedule. 
	A learned drift in a stochastic process and a learned flow layer 
	transport probability toward the next coupling at each step \cite{vargas2024controlled,sps2026}, see \Cref{fig:1}. Every path carries a time-dependent weight
	$e^{-W_t}$, which is used to 
	remove the sampling bias~\cite{jarzynski1997nonequilibrium,crooks1999entropy,neal2001annealed,caselle2016jarzynski}.
	A single set of paths therefore creates ensembles across all intermediate couplings \cite{sps2026,kanwar2026annealed,sexty2026accurate}. Automatic differentiation of the path weights with respect to $\beta_t$ gives higher-order derivatives of observables at every coupling without a coupling-conditioned network. Moreover, the trained networks can be applied to larger lattices.
	Finally, the stochastic update step and the learned flow layer provide independent handles on the optimization of the normalized effective sample size (nESS), a measure of the sampling efficiency that influences how the algorithm scales with the lattice volume.

	\textit{Hybrid nonequilibrium transport.}---We study SU($N$) gauge theory on a periodic $L\times L$ lattice with $N_p = L^2$ plaquettes $U_p$ and the Wilson action
	\begin{equation}
		S_t(U) = \frac{\beta_t}{N}\sum_p \mathrm{Re}\,\mathrm{tr}\left(\id -\,U_p\right).
		\label{eq:wilson_action}
	\end{equation}
	The time-dependent coupling $\beta_t=t\beta_1$ runs according to a linear schedule from $\beta_0=0$, corresponding to the easy-to-sample distribution, to $\beta_1=10$ for SU(2) and $\beta_1=25$ for SU(3) at $t=1$.
	The challenge is to enforce that the generated time-dependent configurations are distributed according to the target distribution at time $t$, i.e., $\pi_t\propto e^{-S_t}$, without having to introduce explicit thermalization or annealing steps.  
	This is achieved by adding additional transport to a stochastic annealing update, which is learned by balancing the forward and backward evolution along the path parametrized by $\beta_t$.

	Using plain annealed Langevin dynamics, links are updated
	with the drift $K^S_t=-\tfrac12\sigma^2(t)\,\nabla S_t$ at the current coupling $\beta_t$ and Gaussian noise of width $\sigma(t)$. This leaves $\pi_t\propto e^{-S_t}$ invariant at fixed $t$, but as $\beta_t$ grows the ensemble lags behind $\pi_t$ and the path weights must then correct a large mismatch. 
	To reduce this mismatch and transport the ensemble along with $\pi_t$, an additional velocity field $u_t$, which solves
	the continuity equation~\cite{vargas2024controlled} 
	$\partial_t\pi_t+\nabla\cdot [\pi_t\,u_t ]=0$,
	is added. 
	In FACT, we split $u_t$ into a stochastic drift ($d$) and a deterministic flow ($f$) part, $u_t = u_t^{d}+u_t^{f}$ \cite{wu2020stochastic,caselle2022stochastic,bulgarelli2025stochastic,arbel2021annealed,matthews2022continual}, see \Cref{fig:1}. The flow velocity $u_t^{f}$ is realized by an invertible flow layer $\Phi_k$. The drift velocity $u_t^{d}$ is added to the Langevin drift in the forward process and subtracted in the backward process, $K^{F,B}_t = K^S_t \pm u_t^{d}$, so that the two drifts satisfy the Nelson relation~\cite{nelson1966derivation}
	\begin{equation}
		K^F_t+K^B_t = \sigma^2(t)\nabla\log\pi_t = -\sigma^2(t)\nabla S_t,
		\label{eq:nelson}
	\end{equation}
	for the instantaneous distribution $\pi_t$. Both drifts are thus fixed by a single network $u_t^{d}$, while in the stochastic path sampler (SPS)~\cite{sps2026} they are learned separately.
	
	With $\Delta t = 1/T$ and $t_k = k\Delta t$, step $k$ is a Langevin move followed by the flow layer and the reverse for the backward process,
	\begin{equation}
		\begin{aligned}
			&\mbox{forward:} 
			&& \tilde U_k = e^{\mathrm{i}\alpha_k^a\tau^a}U_k,
			&& U_{k+1} = \Phi_k(\tilde U_k), 
			\\
			&\mbox{backward:} 
			&& \tilde U_k = \Phi_k^{-1}(U_{k+1}),
			&& U_k = e^{-\mathrm{i}\alpha_k^a\tau^a} \tilde U_k, 
		\end{aligned}
		\label{eq:step}
	\end{equation}
	with $\tau^a$ the generators normalized by $\mathrm{tr}\,\tau^a\tau^b = \tfrac12\delta^{ab}$. Both directions use the same increment 
	\begin{equation}
		\label{eq:incr}
		\alpha_k = \mu^F_k + \sigma(t_k)\sqrt{\Delta t}\,\xi_k, \qquad \xi_k \sim \mathcal{N}(0,I).
	\end{equation}
	The means of the forward and backward transitions are
	\begin{equation}
		\mu^F_k = K^F_{t_k}(U_k)\,\Delta t, \qquad \mu^B_k = K^B_{t_{k+1}}(U_{k+1})\,\Delta t,
	\end{equation}
	each evaluated at the configuration from which its process starts the step. Due to the Nelson relation~\eqref{eq:nelson}, $\mu^B_k$ is not independent of the forward drift.
	
	The path log-weight $W_t$ is the log-ratio of the probabilities of a path under the forward and the backward process. For the Langevin moves, both transition densities are Gaussian with the same width,
	\begin{equation}
		\begin{aligned}
			&q_F(\tilde U_k|U_k) \propto \exp\left[ - \left\|\alpha_k - \mu^F_k\right\|^2/(2\sigma^2(t_k) \Delta t)\right],\\
			&q_B(U_k|\tilde U_k) \propto \exp\left[ - \left\|\alpha_k + \mu^B_k\right\|^2/(2\sigma^2(t_k) \Delta t) \right],
		\end{aligned}
	\end{equation}
	and their prefactors cancel in the ratio. 
	Omitting the Gaussian tails that wrap around the compact group does not bias the estimates at our step size~\cite{supp}. Over the $K$ steps up to $t_K = t$, the Langevin moves contribute
	\begin{equation}
		\begin{aligned}
			W_t^{d} &= \sum_{k=0}^{K-1}\log\frac{q_F(\tilde U_k|U_k)}{q_B(U_k|\tilde U_k)}\\
			&= \sum_{k=0}^{K-1}\frac{\|\alpha_k + \mu^B_k\|^2 - \|\alpha_k - \mu^F_k\|^2}{2\sigma^2(t_k)\,\Delta t}.
		\end{aligned}
		\label{eq:weightd}
	\end{equation}
	The flow layer is deterministic and changes the path density only by its exact log-Jacobian $\ell_k=\log\lvert\det J_{\Phi_k}\rvert$~\cite{boyda2021sampling} (see the Supplement~\cite{supp} for implementation details), so it contributes
	\begin{equation}
		W_t^{f} = -\sum_{k=0}^{K-1}\ell_k.
		\label{eq:weightf}
	\end{equation}
	Combining Eqs.~\eqref{eq:weightd} and~\eqref{eq:weightf} with the action at time $t$, the log-weight up to time $t$ is then
	\begin{equation}
		W_t = W_t^{d} + W_t^{f} + S_t(U_K),
		\qquad
		\mathbb{E}_F[e^{-W_t}] = Z_t,
		\label{eq:weight}
	\end{equation}
	where $U_K$ and $Z_t$ are the configuration and partition function at time $t$ respectively.
	Weighted with $e^{-W_t}$, the configurations generated at time $t$ are distributed according to the target distribution $\pi_t\propto e^{-S_t}$, and expectation values at $\beta_t$ are weighted averages. At $t = 1$ we write $W \equiv W_1$ and $Z \equiv Z_1$.
	
	To implement the above, we first parametrize the drift velocity $u_t^{d}$ by a time-conditioned gauge-equivariant lattice convolutional network (L-CNN)~\cite{favoni2022lattice,aarts2026equivariant} of $2$ layers with $16$ hidden channels and kernel size $2$. Second, the flow layer $\Phi_k$ is a gauge-equivariant coupling layer~\cite{kanwar2020equivariance,boyda2021sampling}. A mask, changed at every step, selects the active links. Each active link $U$ is multiplied by $\hat V$, the projected $\mathrm{U}(N)$ sum of its two frozen staples. An invertible map shifts the eigenangles of $G = U\hat V$ and returns $U \to h_t(G)\hat V^\dagger$, with coefficients learned as functions of $t$ and of invariants of the staple sum. It updates the active links with the learned map $h_t$ of \Cref{fig:1}. To leading order in $\Delta t$, $\Phi_k$ moves the links by $\Delta t\,u^{f}_{t_k}$~\cite{supp}. The noise width $\sigma(t) = \sigma_0 (\sigma_1/\sigma_0)^{t}$ is learned through its endpoints.
	
	The networks $u_t^{d}$ and $\Phi_k$ and the widths $\sigma_{0,1}$ are trained jointly on the loss $\mathcal{L}=\mathbb{E}_F[W]$. 
	Taking the logarithm of Eq.~\eqref{eq:weight} and performing a cumulant expansion,
	\begin{equation}
		\mathcal{L}+\log Z
		= \tfrac12\operatorname{Var}(W)-\tfrac16\kappa_{3}(W)+\cdots,
	\end{equation}
	where $\kappa_3$ is the third cumulant. By Jensen's inequality applied to Eq.~\eqref{eq:weight}, the loss is thus bounded from below by $-\log Z$, and to leading order training minimizes $\operatorname{Var}(W)$. This variance also sets the cost of sampling. For normally distributed $W$, the normalized effective sample size of $M$ paths is \cite{supp}
	\begin{equation}
		\mathrm{nESS}=\frac{\bigl(\sum_m e^{-W_m}\bigr)^2}{M\sum_m e^{-2W_m}} \approx e^{-\operatorname{Var}(W)}.
	\end{equation}        
	We train at $L = 8$ and $T = 1000$ steps, unless stated otherwise.
	
\begin{figure}[!tbp]
		\centering
		\includegraphics[width=\columnwidth]{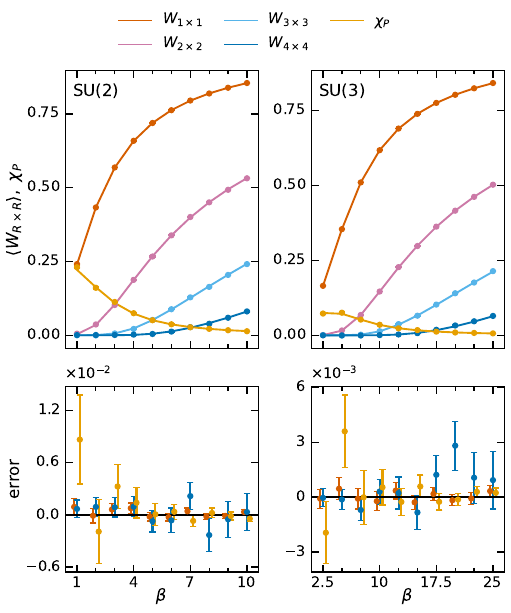}
		\caption{Observables along the coupling schedule from a single FACT evolution 
			at $L = 8$, $T = 1000$, from
			$4096$ paths for SU(2), $\beta_1 = 10$ (left), and SU(3), $\beta_1 = 25$ (right). Top: square Wilson loops
			$W_{R\times R}$, $R = 1$--$4$, and plaquette susceptibility $\chi_P$. Symbols are reweighted estimates and lines are exact values. Bottom: estimate minus exact value for $W_{1\times1}$,
			$W_{4\times4}$, and $\chi_P$. Error bars: bootstrap standard errors.}
		\label{fig:obs}
	\end{figure}

	\textit{Observables at every coupling.}---
	To demonstrate our approach, we show square Wilson loops $W_{R\times R}$ up to $R = 4$ and the plaquette susceptibility $\chi_P$ along the $\beta_t$ path in \Cref{fig:obs}, for both SU(2) and SU(3). These results are obtained for $L = 8, T=1000$, identical to the training setup. We generated $4096$ paths.
	Since $W_t$ is recorded at every step, these paths give observable estimates at all intermediate couplings, of which ten are shown. They agree with their exact values within error for both SU(2) and SU(3). We have verified that neighboring plaquettes factorize at every coupling, as expected for a two-dimensional theory (see End Matter, \Cref{fig:fact}). At $\beta_1$ the learned flow has an nESS of $0.662$ for SU(2) and
	$0.242$ for SU(3). The nESS decreases smoothly along the path as $\mathrm{Var}\,W_t$ grows almost linearly in $\beta_t$ [see End Matter, \Cref{fig:varw}].
	
	\textit{Differentiable paths.}---The path weight in Eq.~\eqref{eq:weight} depends on the coupling through the
	schedule $\beta_t = t\beta_1$, so varying $\beta_1$ at fixed $t$ with the networks and noise $\xi_k$ held fixed gives thermodynamic quantities at every coupling. Since $\mathbb{E}_F[e^{-W_t}] = Z_t$ holds for every $\beta_t$, the free energy per plaquette and its derivatives follow from
	\begin{equation}
		f_t = -\frac{\log Z_t}{N_p} = -\frac{\log\,\mathbb{E}_F[e^{-W_t}]}{N_p}, \qquad f_t^{(n)} = \frac{d^n f_t}{d\beta_t^n},
		\label{eq:fdn}
	\end{equation}
	estimated using $\hat Z_t = M^{-1}\sum_m e^{-W_{t,m}}$.
	
	\begin{figure}[!tbp]
		\centering
		\includegraphics[width=\columnwidth]{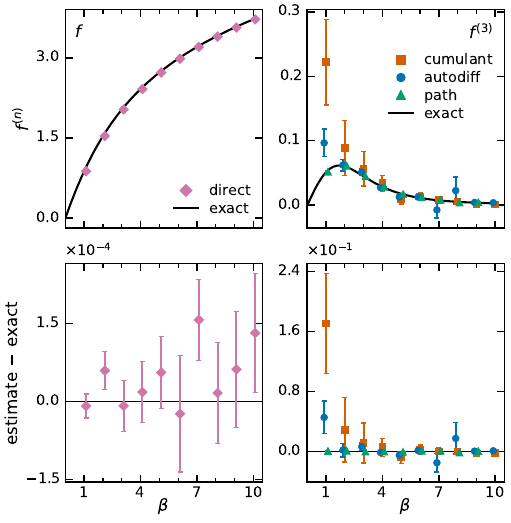}
		\caption{Free energy and its third derivative in SU(2) along the path for the learned flow, $L=16$, $M = 4096$ paths per coupling. The networks are trained at $L = 8$ and applied at $L = 16$ without retraining: left $f$, right $f^{(3)}$ against $\beta$. Top: estimates and the exact curve (line). Bottom: estimate minus exact. Error bars: bootstrap standard errors, $1000$ resamples over paths.}
		\label{fig:derivs}
	\end{figure}
	We compare $f_t^{(n)}$ using three estimators on the same paths. (i) The cumulant estimator uses $\log Z_t$ as generating function. Its $\beta_t$-derivatives are, up to a sign, cumulants of the action. Accordingly, all orders can be estimated from the reweighted paths at no extra simulation cost. (ii) Automatic differentiation takes forward-mode derivatives $\partial_{\beta_t}^n W_t$ of each path's weight
	$W_t$ at fixed noise. (iii) The path route fits the free-energy curve $\hat f_t$ around each $\beta_t$ with a polynomial of degree $n+2$ and differentiates the fit. The fit window is chosen to minimize the estimated mean squared error (MSE)~\cite{supp}.
	
	In \Cref{fig:derivs} we show $f$ and $f^{(3)}$ for SU(2) at $L = 16$ for networks trained at $L = 8$.
	The SU(3) results for $f$ and $f^{(3)}$ are shown in the End Matter, \Cref{fig:derivs_su3}, 
	while $f^{(1)}$ and $f^{(2)}$ appear in the Supplement~\cite{supp}. 
	Overall, the three estimators show   
	a clear progression of increasing precision and accuracy, from the cumulant estimator to autodiff and the path route, capturing also the non-monotonic behavior of $f^{(3)}$ near $\beta \approx 1.7$. The cumulant estimator has the largest uncertainties and shows minor deviations in $f^{(2)}$ and $f^{(3)}$ at weak coupling. Autodiff reduces the error and tracks the exact curves more closely across all three orders, while the path route is the most precise.   
	Note that $f^{(1)}$ and $f^{(2)}$ are the mean action density and, up to sign, the plaquette susceptibility, the analogs of the internal energy and the specific heat in statistical mechanics. 
	
	\textit{Sources of weight variance.}---We now construct and compare three samplers to isolate the effect of the learned drift and flow layer. The learned flow (LF) is FACT as described above. The identity flow (IF) replaces the flow layer by the identity ($\ell_k = 0$, $u_t^{f} = 0$). The annealed flow (AF) keeps the flow layer but switches off the drift network ($u_t^d = 0$).
	All three samplers are consistent after reweighting, but
	differ in cost, set by the weight variance per plaquette $v = \mathrm{Var}\,W/N_p$.
	
	\begin{figure}[!tbp]
		\centering
		\includegraphics[width=\columnwidth]{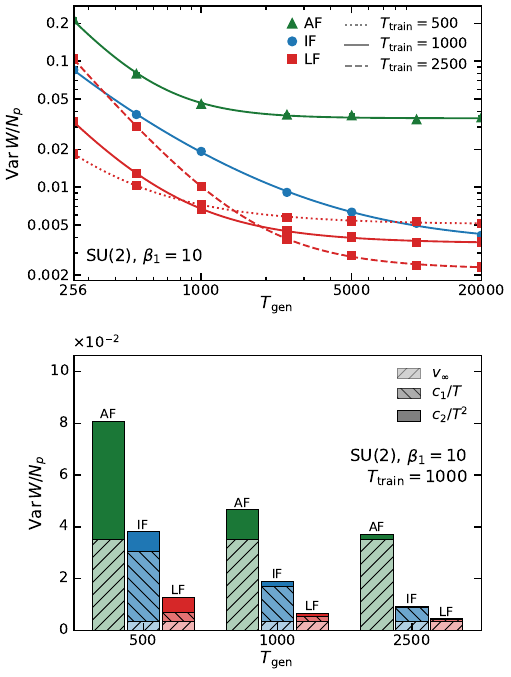}
		\caption{Weight variance per plaquette $\mathrm{Var}\,W/N_p$ for SU(2), $\beta_1 = 10$.
			Top: $\mathrm{Var}\,W/N_p$ against $T_{\mathrm{gen}}$ with the fits of
			Eq.~\eqref{eq:law} for the learned flow (red) trained at $T_{\mathrm{train}} = 500$, $1000$, $2500$, identity flow (blue), and
			annealed flow (green) at $T_{\mathrm{train}} = 1000$.
			Bottom: breakdown into the terms of Eq.~\eqref{eq:law}, fitted over $T_{\mathrm{gen}} = 256$--$20\,000$
			steps. Error bars:
			bootstrap standard errors over $4096$ paths.}
		\label{fig:law}
	\end{figure}
	
	For finite $T$, the weight variance can be written as
	\begin{equation}
		v(T) \equiv \frac{\operatorname{Var}W}{N_p} = v_\infty + \frac{c_1}{T} + \frac{c_2}{T^2}+O(T^{-3}).
		\label{eq:law}
	\end{equation}
	We can identify the various contributions as follows. 
	By expanding each step of
	Eq.~\eqref{eq:weight} up to first order in $1/T$, $W_t$ splits into
	two parts~\cite{supp},
	\begin{equation}
		\begin{aligned}
			&W_t = \int_0^t R_{t'}\,dt' + \mathcal{N}_t + O(1/T),\\
			&R_{t} = \partial_{t}S_{t} + u_{t}\cdot\nabla S_{t} - \nabla\cdot u_{t},\\
			&\mathcal{N}_t = -\sum_{t_k<t}\Bigl[\xi_k^\top(\nabla u_{t_k}^{d})\,\xi_k - \nabla\cdot u_{t_k}^{d}\Bigr]\Delta t.
		\end{aligned}
		\label{eq:bridge}
	\end{equation}
	The transport residual $R_t$~\cite{ihssen2025generative} measures how well the learned total velocity $u_t$ carries the ensemble from one coupling
	to the next. At $t=1$, the variance per plaquette of the first term approaches $v_\infty$ 
	as $T\to\infty$. 
	The noise term $\mathcal{N}_t$ accumulates the variance of a one-sample estimate of $\nabla\cdot u_t^{d}$~\cite{hutchinson1989estimator} made with the forward-process noise $\xi_k$, where only the drift velocity $u_t^{d}$ contributes, because the flow velocity $u_t^{f}$ is deterministic. Together with the cross terms, $\mathcal{N}_t$ determines the slope $c_1$ in Eq.~\eqref{eq:law}.
	
	In \Cref{fig:law} (top) we show fits of Eq.~\eqref{eq:law} for networks trained at $T_{\rm train} = 500$, $1000$, and $2500$. The weight variance of all three samplers decreases with $T_{\rm gen}$. At fixed $T_{\rm gen}$, LF trained at $T_{\rm train} \approx T_{\rm gen}$ gives the lowest $v$, and its lead over IF shrinks at large $T_{\rm gen}$, where $c_1/T$ becomes small.
	In \Cref{fig:law} (bottom) we split $v$ into the terms of Eq.~\eqref{eq:law} for $T_{\rm train} = 1000$. IF and LF have the same $v_\infty$, while for AF it is ten times larger, because the flow layer alone cannot learn the transport velocity well. With $u_t^d = 0$, AF has $\mathcal{N}_t = 0$ by Eq.~\eqref{eq:bridge}, and its fitted $c_1$ is zero within error~\cite{supp}. Relative to IF, LF lowers $c_1$ by 87.5\%. Part of the transport moves into the flow layer, whose exact log-Jacobian does not contribute to $\mathcal{N}_t$, and the smaller drift lowers $c_1$. The total $v$ at $T_{\rm gen} = 1000$ falls by a factor of $2.9$. Enlarging the L-CNN kernel, training at larger $L_{\rm train}$, or increasing $T_{\rm train}$ lowers $v_\infty$ but leaves $c_1$ nearly unchanged (End Matter, \Cref{fig:levers}). The SU(3) counterpart of \Cref{fig:law} is in the Supplement~\cite{supp}.
	
	Equation~\eqref{eq:law} thus separates three sources of weight variance. The residual $v_\infty$ is set by the quality of the learned transport and by how fast the dynamics decorrelates the residual along the path~\cite{supp}, the noise term $c_1/T$ by the size of the drift, and $c_2/T^2$ by the finite step, which matters only for short paths. Since the number of raw paths needed per effective sample grows as $e^{N_p v}$ while the compute cost per path grows linearly in $T$, the most efficient $T_{\rm gen}$ grows with the volume (End Matter, \Cref{fig:tgen}).

	\begin{figure}[!tbp]
		\centering
		\includegraphics[width=\columnwidth]{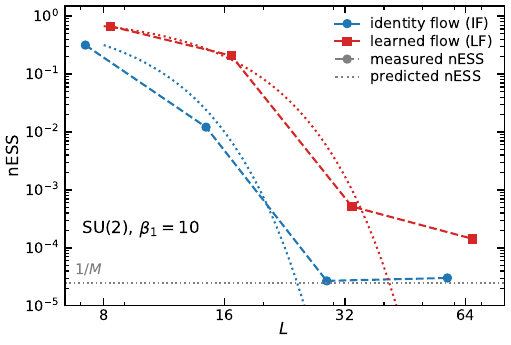}
		\caption{Normalized effective sample size $\mathrm{nESS}$ against $L$ for SU(2) with $\beta_1 = 10, L_{\mathrm{train}} = 8$:
			identity flow (IF, blue circles) and learned flow (LF, red squares), dashed lines: measured $\mathrm{nESS}$. Dotted: predicted $\mathrm{nESS}_L
			\approx \mathrm{nESS}_8^{(L/8)^2}$. Gray dotted: $1/M$, with $M = 40\,960$.}
		\label{fig:nsa}
	\end{figure}
	
	\textit{Volume scaling.}---The networks are local and gauge equivariant, so they run on any lattice size, and the log-weight
	variance per plaquette $v = \mathrm{Var}\,W/N_p$ is intensive~\cite{supp}. The
	normalized effective sample size of an unresampled pool therefore falls as $\mathrm{nESS}_L\approx\mathrm{nESS}_8^{(L/8)^2}$. 
	This is demonstrated in \Cref{fig:nsa}, where the dotted line is the predicted scaling.
	An unbiased estimate of the nESS requires $M \gtrsim 1/\mathrm{nESS}^2$. For $M = 40\,960$, the pools for LF at $L = 64$ and IF at $L = 32$ and $64$ fall far below this bound and contain too few low-weight paths, which is the reason their nESS estimates are biased.

	\textit{Outlook.}---With FACT we have established a general framework for differentiable, data-free nonequilibrium sampling along a parameter path, applied here to two-dimensional SU($N$) gauge theories. It exposes a structural variance law that applies well beyond this case.
	In this setup, configurations are moved along an annealing path with a learned drift and a deterministic flow layer. Its path weights give observables and free energies across all intermediate couplings without training data. Differentiating those weights at fixed noise gives free-energy derivatives along the full path from one trained network. The flow layer carries part of the transport with an exact log-Jacobian and leaves the drift with a much smaller correction. This reduces the Hutchinson noise and cuts the weight variance severalfold. The remaining variance comes from the transport error $v_\infty$ and the smaller drift noise. Lowering $v_\infty$ by better training is the next step toward larger volumes and four-dimensional gauge theories.
	
	The schedule of action parameters can be designed 
	according to the physics question under consideration; the only requirement is a differentiable log-density.
	An example in lattice QCD is a schedule for the gauge coupling and quark masses along a line of constant physics, and similar schedules can be explored in spin and field theories, molecular systems, and Bayesian inference.
	Since the decomposition of Eq.~\eqref{eq:law} separates the error of the learned transport from the noise of the stochastic steps, it shows which part of a sampler limits its weight variance and can therefore guide the design of other learned samplers.
	
	\textit{Acknowledgments.}---
	We thank Biagio Lucini, Shiyang Chen, and Moxian Qian for collaboration on related work.
	KZ thanks JMP for hospitality at ITP/HU, BL for hospitality at QMUL, and GA for hospitality at BU.
	RT and KZ are supported by the Ministry of Science and Technology of China under Grant
	No.~2024YFA1611004, the National Natural Science Foundation of China (NSFC) under Grant No.~92570117, and the
	Shenzhen Peacock fund under Grant No.~2023TC0179. KZ also acknowledges support from the ExtreMe Matter Institute EMMI at the GSI Helmholtzzentrum f\"ur Schwerionenforschung (Darmstadt, Germany). RT is also supported by the Guangdong Provincial Support Program for Overseas Postdoctoral Talents.
	GA is supported by the W\"ubben Stiftung Wissenschaft. RK and JMP are supported by the Deutsche Forschungsgemeinschaft (DFG, German Research Foundation) under Germany’s Excellence Strategy EXC 2181/1 -- 390900948 (the Heidelberg STRUCTURES Excellence Cluster) and the Collaborative Research Centre SFB 1225 -- 273811115 (ISOQUANT).

	\textit{Data availability.}---The code and numerical data underlying the figures in this Letter and its Supplemental
	Material will be released publicly upon publication and are available from the authors upon reasonable request.
	
	\textit{AI Use Disclosure.}---The authors used Claude (Anthropic), OpenAI (ChatGPT), and Gemini (Google) to assist with the literature review,
	the manuscript and the code, and to refine the notation.

	\FloatBarrier
	\bibliography{refs}

@article{Zhou:2023pti,
    author = "Zhou, Kai and Wang, Lingxiao and Pang, Long-Gang and Shi, Shuzhe",
    title = "{Exploring QCD matter in extreme conditions with Machine Learning}",
    eprint = "2303.15136",
    archivePrefix = "arXiv",
    primaryClass = "hep-ph",
    doi = "10.1016/j.ppnp.2023.104084",
    journal = "Prog. Part. Nucl. Phys.",
    volume = "135",
    pages = "104084",
    year = "2024"
}

@article{sps2026,
    author = "Chen, Shiyang and Qian, Moxian and Aarts, Gert and Lucini, Biagio and Zhou, Kai",
    title = "{Stochastic path sampler for lattice field theory}",
    eprint = "2606.13790",
    archivePrefix = "arXiv",
    primaryClass = "hep-lat",
    doi = "10.1007/JHEP11(2026)164",
    journal = "JHEP",
    volume = "11",
    number = "2026",
    pages = "164",
    year = "2026"
}

@article{aarts2026equivariant,
  author = {Aarts, Gert and Habibi, Diaa E. and Ipp, Andreas and M{\"u}ller, David I. and Ranner, Thomas R. and Wang, Lingxiao and Wang, Wei and Zhu, Qianteng},
  title = {Generalizable Equivariant Diffusion Models for Non-Abelian Lattice Gauge Theory},
  eprint = {2601.19552},
  archivePrefix = {arXiv},
  primaryClass = {hep-lat},
  year = {2026},
    journal = "Phys. Rev. Lett.",
    volume = "137",
    pages = "251905",
    doi = {10.1103/lhpb-v7q7}
}

@misc{aarts2026foundations,
  author = {Aarts, Gert and Habibi, Diaa E. and Ipp, Andreas and M{\"u}ller, David I. and Ranner, Thomas R. and Wang, Lingxiao and Wang, Wei and Zhu, Qianteng},
  title = {Generalizable Equivariant Diffusion Models for Non-Abelian Lattice Gauge Theory: Analytical Foundations and Numerical Scaling Tests},
  eprint = {2611.03530},
  archivePrefix = {arXiv},
  primaryClass = {hep-lat},
  year = {2026}
}

@article{favoni2022lattice,
  author = {Favoni, Matteo and Ipp, Andreas and M{\"u}ller, David I. and Schuh, Daniel},
  title = {Lattice Gauge Equivariant Convolutional Neural Networks},
  journal = {Phys. Rev. Lett.},
  volume = {128},
  pages = {032003},
  year = {2022},
  eprint = {2012.12901},
  archivePrefix = {arXiv},
  primaryClass = {hep-lat},
  doi = {10.1103/PhysRevLett.128.032003}
}

@article{bulgarelli2025stochastic,
  author = {Bulgarelli, Andrea and Cellini, Elia and Nada, Alessandro},
  title = {Scaling of stochastic normalizing flows in {SU}(3) lattice gauge theory},
  journal = {Phys. Rev. D},
  volume = {111},
  pages = {074517},
  year = {2025},
  eprint = {2412.00200},
  archivePrefix = {arXiv},
  primaryClass = {hep-lat},
  doi = {10.1103/PhysRevD.111.074517}
}

@article{caselle2022stochastic,
  author = {Caselle, Michele and Cellini, Elia and Nada, Alessandro and Panero, Marco},
  title = {Stochastic normalizing flows as non-equilibrium transformations},
  journal = {JHEP},
  volume = {07},
  number = {2022},
  pages = {015},
  year = {2022},
  eprint = {2201.08862},
  archivePrefix = {arXiv},
  primaryClass = {hep-lat},
  doi = {10.1007/JHEP07(2022)015}
}

@misc{yallup2025sequential,
  author = {Yallup, David},
  title = {Particle {M}onte {C}arlo methods for lattice field theory},
  eprint = {2511.15196},
  archivePrefix = {arXiv},
  primaryClass = {stat.ML},
  year = {2025}
}

@misc{kanwar2026annealed,
  author = {Kanwar, Gurtej and Vega, Octavio},
  title = {Annealed sampling of diffusion models in lattice field theory},
  eprint = {2610.35792},
  archivePrefix = {arXiv},
  primaryClass = {hep-lat},
  year = {2026}
}

@misc{sexty2026accurate,
  author = {Sexty, D{\'e}nes},
  title = {Accurate sampling from diffusion models},
  eprint = {2609.29902},
  archivePrefix = {arXiv},
  primaryClass = {hep-lat},
  year = {2026}
}

@article{caselle2016jarzynski,
  author = {Caselle, Michele and Costagliola, Gianluca and Nada, Alessandro and Panero, Marco and Toniato, Arianna},
  title = {Jarzynski's theorem for lattice gauge theory},
  journal = {Phys. Rev. D},
  volume = {94},
  pages = {034503},
  year = {2016},
  doi = {10.1103/PhysRevD.94.034503},
  eprint = {1604.05544},
  archivePrefix = {arXiv},
  primaryClass = {hep-lat}
}

@article{albergo2019flow,
  author = {Albergo, M. S. and Kanwar, G. and Shanahan, P. E.},
  title = {Flow-based generative models for {M}arkov chain {M}onte {C}arlo in lattice field theory},
  journal = {Phys. Rev. D},
  volume = {100},
  pages = {034515},
  year = {2019},
  eprint = {1904.12072},
  archivePrefix = {arXiv},
  primaryClass = {hep-lat},
  doi = {10.1103/PhysRevD.100.034515}
}

@article{kanwar2020equivariance,
  author = {Kanwar, Gurtej and Albergo, Michael S. and Boyda, Denis and Cranmer, Kyle and Hackett, Daniel C. and Racani{\`e}re, S{\'e}bastien and Rezende, Danilo Jimenez and Shanahan, Phiala E.},
  title = {Equivariant flow-based sampling for lattice gauge theory},
  journal = {Phys. Rev. Lett.},
  volume = {125},
  pages = {121601},
  year = {2020},
  eprint = {2003.06413},
  archivePrefix = {arXiv},
  primaryClass = {hep-lat},
  doi = {10.1103/PhysRevLett.125.121601}
}

@article{schaefer2011critical,
  author = {Schaefer, Stefan and Sommer, Rainer and Virotta, Francesco},
  title = {Critical slowing down and error analysis in lattice {QCD} simulations},
  journal = {Nucl. Phys. B},
  volume = {845},
  pages = {93--119},
  year = {2011},
  eprint = {1009.5228},
  archivePrefix = {arXiv},
  primaryClass = {hep-lat},
  doi = {10.1016/j.nuclphysb.2010.11.020}
}

@article{jarzynski1997nonequilibrium,
  author = {Jarzynski, C.},
  title = {Nonequilibrium equality for free energy differences},
  journal = {Phys. Rev. Lett.},
  volume = {78},
  pages = {2690--2693},
  year = {1997},
  eprint = {cond-mat/9610209},
  archivePrefix = {arXiv},
  doi = {10.1103/PhysRevLett.78.2690}
}

@article{crooks1999entropy,
  author = {Crooks, Gavin E.},
  title = {Entropy production fluctuation theorem and the nonequilibrium work relation for free energy differences},
  journal = {Phys. Rev. E},
  volume = {60},
  pages = {2721--2726},
  year = {1999},
  eprint = {cond-mat/9901352},
  archivePrefix = {arXiv},
  doi = {10.1103/PhysRevE.60.2721}
}

@article{neal2001annealed,
  author = {Neal, Radford M.},
  title = {Annealed importance sampling},
  journal = {Stat. Comput.},
  volume = {11},
  number = {2},
  pages = {125--139},
  year = {2001},
  eprint = {physics/9803008},
  archivePrefix = {arXiv},
  doi = {10.1023/A:1008923215028}
}

@article{nelson1966derivation,
  author = {Nelson, Edward},
  title = {Derivation of the {S}chr{\"o}dinger equation from {N}ewtonian mechanics},
  journal = {Phys. Rev.},
  volume = {150},
  pages = {1079--1085},
  year = {1966},
  doi = {10.1103/PhysRev.150.1079}
}

@inproceedings{vargas2024controlled,
  author = {Vargas, Francisco and Padhy, Shreyas and Blessing, Denis and N{\"u}sken, Nikolas},
  title = {Transport meets variational inference: Controlled {M}onte {C}arlo diffusions},
  booktitle = {International Conference on Learning Representations (ICLR)},
  year = {2024},
  eprint = {2307.01050},
  archivePrefix = {arXiv}
}

@inproceedings{chen2025sequential,
  author = {Chen, Junhua and Richter, Lorenz and Berner, Julius and Blessing, Denis and Neumann, Gerhard and Anandkumar, Anima},
  title = {Sequential controlled {L}angevin diffusions},
  booktitle = {International Conference on Learning Representations (ICLR)},
  year = {2025},
  eprint = {2412.07081},
  archivePrefix = {arXiv}
}

@article{hutchinson1989estimator,
  author = {Hutchinson, M. F.},
  title = {A stochastic estimator of the trace of the influence matrix for {L}aplacian smoothing splines},
  journal = {Commun. Stat. Simul. Comput.},
  volume = {18},
  number = {3},
  pages = {1059--1076},
  year = {1989},
  doi = {10.1080/03610918908812806}
}

@article{migdal1975recursion,
  author = {Migdal, A. A.},
  title = {Recursion equations in gauge field theories},
  journal = {Sov. Phys. JETP},
  volume = {42},
  pages = {413--418},
  year = {1975}
}

@article{drouffe1983strong,
  author = {Drouffe, Jean-Michel and Zuber, Jean-Bernard},
  title = {Strong coupling and mean field methods in lattice gauge theories},
  journal = {Phys. Rept.},
  volume = {102},
  pages = {1--119},
  year = {1983},
  doi = {10.1016/0370-1573(83)90034-0}
}

@article{rusakov1990loop,
  author = {Rusakov, B. Ye.},
  title = {Loop averages and partition functions in {U}({N}) gauge theory on two-dimensional manifolds},
  journal = {Mod. Phys. Lett. A},
  volume = {5},
  pages = {693--703},
  year = {1990},
  doi = {10.1142/S0217732390000780}
}

@book{higham2008functions,
  author = {Higham, Nicholas J.},
  title = {Functions of Matrices: Theory and Computation},
  publisher = {SIAM},
  address = {Philadelphia},
  year = {2008},
  doi = {10.1137/1.9780898717778}
}

@inproceedings{kingma2015adam,
  author = {Kingma, Diederik P. and Ba, Jimmy},
  title = {Adam: A method for stochastic optimization},
  booktitle = {International Conference on Learning Representations (ICLR)},
  year = {2015},
  eprint = {1412.6980},
  archivePrefix = {arXiv}
}

@inproceedings{loshchilov2017sgdr,
  author = {Loshchilov, Ilya and Hutter, Frank},
  title = {{SGDR}: Stochastic gradient descent with warm restarts},
  booktitle = {International Conference on Learning Representations (ICLR)},
  year = {2017},
  eprint = {1608.03983},
  archivePrefix = {arXiv}
}

@misc{chen2016training,
  author = {Chen, Tianqi and Xu, Bing and Zhang, Chiyuan and Guestrin, Carlos},
  title = {Training deep nets with sublinear memory cost},
  eprint = {1604.06174},
  archivePrefix = {arXiv},
  primaryClass = {cs.LG},
  year = {2016}
}

@article{noe2019boltzmann,
  author = {No{\'e}, Frank and Olsson, Simon and K{\"o}hler, Jonas and Wu, Hao},
  title = {Boltzmann generators: Sampling equilibrium states of many-body systems with deep learning},
  journal = {Science},
  volume = {365},
  pages = {eaaw1147},
  year = {2019},
  eprint = {1812.01729},
  archivePrefix = {arXiv},
  doi = {10.1126/science.aaw1147}
}

@article{bonanno2026scaling,
    author = "Bonanno, Claudio and Bulgarelli, Andrea and Cellini, Elia and Nada, Alessandro and Panfalone, Dario and Vadacchino, Davide and Verzichelli, Lorenzo",
    title = "{Scaling flow-based approaches for topology sampling in SU(3) gauge theory}",
    eprint = "2510.25704",
    archivePrefix = "arXiv",
    primaryClass = "hep-lat",
    doi = "10.1007/JHEP04(2026)051",
    journal = "JHEP",
    volume = "04",
    number = "2026",
    pages = "051",
    year = "2026"
}

@article{abbott2023aspects,
  author = {Abbott, Ryan and Albergo, Michael S. and Botev, Aleksandar and Boyda, Denis and Cranmer, Kyle and Hackett, Daniel C. and Matthews, Alexander G. D. G. and Racani{\`e}re, S{\'e}bastien and Razavi, Ali and Rezende, Danilo J. and Romero-L{\'o}pez, Fernando and Shanahan, Phiala E. and Urban, Julian M.},
  title = {Aspects of scaling and scalability for flow-based sampling of lattice {QCD}},
  journal = {Eur. Phys. J. A},
  volume = {59},
  pages = {257},
  year = {2023},
  eprint = {2211.07541},
  archivePrefix = {arXiv},
  primaryClass = {hep-lat},
  doi = {10.1140/epja/s10050-023-01154-w}
}

@article{boyda2021sampling,
  author = {Boyda, Denis and Kanwar, Gurtej and Racani{\`e}re, S{\'e}bastien and Rezende, Danilo Jimenez and Albergo, Michael S. and Cranmer, Kyle and Hackett, Daniel C. and Shanahan, Phiala E.},
  title = {Sampling using {SU}({N}) gauge equivariant flows},
  journal = {Phys. Rev. D},
  volume = {103},
  pages = {074504},
  year = {2021},
  eprint = {2008.05456},
  archivePrefix = {arXiv},
  primaryClass = {hep-lat},
  doi = {10.1103/PhysRevD.103.074504}
}

@article{wang2024diffusion,
  author = {Wang, Lingxiao and Aarts, Gert and Zhou, Kai},
  title = {Diffusion models as stochastic quantization in lattice field theory},
  journal = {JHEP},
  volume = {05},
  number = {2024},
  pages = {060},
  year = {2024},
  eprint = {2309.17082},
  archivePrefix = {arXiv},
  primaryClass = {hep-lat},
  doi = {10.1007/JHEP05(2024)060}
}

@article{zhu2026physics,
  author = {Zhu, Qianteng and Aarts, Gert and Wang, Wei and Zhou, Kai and Wang, Lingxiao},
  title = {Physics-conditioned diffusion models for lattice gauge theory},
  journal = {JHEP},
  volume = {03},
  number = {2026},
  pages = {111},
  year = {2026},
  eprint = {2502.05504},
  archivePrefix = {arXiv},
  primaryClass = {hep-lat},
  doi = {10.1007/JHEP03(2026)111}
}

@inproceedings{wu2020stochastic,
  author = {Wu, Hao and K{\"o}hler, Jonas and No{\'e}, Frank},
  title = {Stochastic normalizing flows},
  booktitle = {Advances in Neural Information Processing Systems 33},
  year = {2020},
  eprint = {2002.06707},
  archivePrefix = {arXiv}
}

@inproceedings{arbel2021annealed,
  author = {Arbel, Michael and Matthews, Alexander G. D. G. and Doucet, Arnaud},
  title = {Annealed flow transport {M}onte {C}arlo},
  booktitle = {International Conference on Machine Learning (ICML)},
  year = {2021},
  eprint = {2102.07501},
  archivePrefix = {arXiv}
}

@inproceedings{matthews2022continual,
  author = {Matthews, Alexander G. D. G. and Arbel, Michael and Rezende, Danilo J. and Doucet, Arnaud},
  title = {Continual repeated annealed flow transport {M}onte {C}arlo},
  booktitle = {International Conference on Machine Learning (ICML)},
  series = {PMLR},
  volume = {162},
  year = {2022},
  eprint = {2201.13117},
  archivePrefix = {arXiv}
}

@misc{supp,
  note = {See Supplemental Material appended below for the derivation of the path weight and variance scaling law (Sec.~A), the network architecture, training, and generation (Sec.~B), the free-energy derivatives (Sec.~C), fits and tests of the variance scaling law (Sec.~D), volume intensivity and statistical efficiency (Sec.~E), and the computational cost of effective paths (Sec.~F)}
}

@article{ihssen2025generative,
  author = {Ihssen, Friederike and Kapust, Renzo and Pawlowski, Jan M.},
  title = {Generative sampling with physics-informed kernels},
  journal = {SciPost Phys.},
  volume = {21},
  pages = {139},
  year = {2026},
  doi = {10.21468/SciPostPhys.21.6.139},
  eprint = {2510.26678},
  archivePrefix = {arXiv},
  primaryClass = {hep-lat}
}

@misc{ihssen2026sign,
  author = {Ihssen, Friederike and Kapust, Renzo and Pawlowski, Jan M.},
  title = {Solving sign problems with physics-informed kernels},
  year = {2026},
  eprint = {2603.03159},
  archivePrefix = {arXiv},
  primaryClass = {hep-lat}
}

@misc{fukushima2026fermionic,
  author = {Fukushima, Kenji and Ihssen, Friederike and Kapust, Renzo and Pawlowski, Jan M.},
  title = {Solving fermionic sign problems with physics-informed kernels},
  year = {2026},
  eprint = {2611.27768},
  archivePrefix = {arXiv},
  primaryClass = {hep-lat}
}

@inproceedings{tancik2020fourier,
  author    = {Tancik, Matthew and Srinivasan, Pratul P. and Mildenhall, Ben and Fridovich-Keil, Sara and Raghavan, Nithin and Singhal, Utkarsh and Ramamoorthi, Ravi and Barron, Jonathan T. and Ng, Ren},
  title     = {Fourier Features Let Networks Learn High Frequency Functions in Low Dimensional Domains},
  booktitle = {Advances in Neural Information Processing Systems},
  volume    = {33},
  year      = {2020},
  eprint    = {2006.10739},
  archivePrefix = {arXiv}
}

@article{bjorck1971iterative,
  author  = {Bj{\"o}rck, {\AA}ke and Bowie, C.},
  title   = {An Iterative Algorithm for Computing the Best Estimate of an Orthogonal Matrix},
  journal = {SIAM J. Numer. Anal.},
  volume  = {8},
  number  = {2},
  pages   = {358--364},
  year    = {1971}
}

@article{calonico2018effect,
  title = {On the effect of bias estimation on coverage accuracy in nonparametric inference},
  author = {Calonico, Sebastian and Cattaneo, Matias D. and Farrell, Max H.},
  journal = {J. Am. Stat. Assoc.},
  volume = {113},
  number = {522},
  pages = {767--779},
  year = {2018},
  doi = {10.1080/01621459.2017.1285776}
}

@article{green1954markoff,
  author = {Green, Melville S.},
  title = {Markoff Random Processes and the Statistical Mechanics of Time-Dependent Phenomena. {II}. {I}rreversible Processes in Fluids},
  journal = {J. Chem. Phys.},
  volume = {22},
  pages = {398--413},
  year = {1954},
  doi = {10.1063/1.1740082}
}

@article{kubo1957statistical,
  author = {Kubo, Ryogo},
  title = {Statistical-Mechanical Theory of Irreversible Processes. {I}. {G}eneral Theory and Simple Applications to Magnetic and Conduction Problems},
  journal = {J. Phys. Soc. Jpn.},
  volume = {12},
  pages = {570--586},
  year = {1957},
  doi = {10.1143/JPSJ.12.570}
}

@book{Gattringer:2010zz,
    author = "Gattringer, Christof and Lang, Christian B.",
    title = "{Quantum chromodynamics on the lattice}",
    doi = "10.1007/978-3-642-01850-3",
    isbn = "978-3-642-01849-7, 978-3-642-01850-3",
    publisher = "Springer",
    address = "Berlin",
    volume = "788",
    year = "2010"
}

@article{Carrasquilla_2017,
   title={Machine learning phases of matter},
   volume={13},
   ISSN={1745-2481},
   url={http://dx.doi.org/10.1038/nphys4035},
   DOI={10.1038/nphys4035},
   number={5},
   journal={Nat. Phys.},
   publisher={Springer Science and Business Media LLC},
   author={Carrasquilla, Juan and Melko, Roger G.},
   year={2017},
   month=Feb, pages={431--434},
  eprint = {1605.01735},
  archivePrefix = {arXiv},
  primaryClass = {cond-mat.str-el}
}

@book{Huang1987,
  author    = {Huang, Kerson},
  title     = "{Statistical Mechanics}",
  edition   = {2},
  year      = {1987},
  publisher = {John Wiley \& Sons},
  address   = {New York},
  isbn      = {0-471-81518-7}
}

@article{kirkpatrick1983optimization,
  title     = "{Optimization by Simulated Annealing}",
  author    = {Kirkpatrick, S. and Gelatt, C. D. and Vecchi, M. P.},
  journal   = {Science},
  volume    = {220},
  number    = {4598},
  pages     = {671--680},
  year      = {1983},
  month     = may,
  publisher = {American Association for the Advancement of Science},
  doi       = {10.1126/science.220.4598.671}
}

@inproceedings{sohldickstein2015deepunsupervisedlearningusing,
  title={Deep unsupervised learning using nonequilibrium thermodynamics},
  author={Sohl-Dickstein, Jascha and Weiss, Eric and Maheswaranathan, Niru and Ganguli, Surya},
  booktitle={International Conference on Machine Learning},
  volume={37},
  pages={2256--2265},
  year={2015},
  organization={PMLR},
  eprint={1503.03585},
  archivePrefix={arXiv},
  primaryClass={cs.LG},
}

@inproceedings{song2020generativemodelingestimatinggradients,
  title={Generative modeling by estimating gradients of the data distribution},
  author={Song, Yang and Ermon, Stefano},
  booktitle={Advances in Neural Information Processing Systems},
  volume={32},
  year={2019},
  eprint={1907.05600},
  archivePrefix={arXiv},
  primaryClass={cs.LG},
}
	
	\clearpage
	\section*{End Matter}
	
	\textit{Plaquette factorization.}---The drift and the flow layer update each link from nearby links and plaquettes. Such local updates can couple neighboring links and produce correlations between adjacent plaquettes that the exact theory does not have. In two dimensions these correlations vanish exactly at every coupling, so plaquette factorization tests whether the sampler reproduces the correct local joint distribution.
	
\begin{figure}[bp]
		\centering
		\includegraphics[width=\columnwidth]{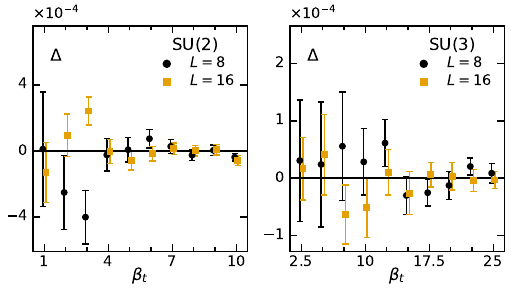}
		\caption{Plaquette factorization measure $\Delta$ for SU(2) (left) and SU(3) (right) along the $\beta_t$ path for the learned flow (LF), trained at $L = 8$ and evaluated at $L = 8$ and $16$, at ten $\beta_t$ values, using $M = 4096$ paths. Error bars are obtained using delete-one-block jackknife over $64$ blocks of paths.}
		\label{fig:fact}
	\end{figure}

	For two plaquettes $P$ and $P'$ sharing one link, we define~\cite{aarts2026foundations}
	\begin{equation}
		O_+ = \frac{1}{N^2}\,\mathrm{Re}\,\mathrm{tr}\,U_P\,\mathrm{tr}\,U_{P'},
		\qquad
		O_P = \frac{1}{N}\,\mathrm{Re}\,\mathrm{tr}\,U_P.
		\label{eq:opm}
	\end{equation}
	Factorization implies $\langle O_+\rangle = \langle O_P\rangle^2$ up to finite-volume corrections, so the connected correlator
	\begin{equation}
		\Delta = \langle O_+\rangle - \langle O_P\rangle^2,
		\label{eq:d57}
	\end{equation}
	should vanish within statistical errors. In \Cref{fig:fact} we show $\Delta$ measured with $e^{-W_t}$ reweighting across ten $\beta$ values at $L=8$ and $16$ for the learned flow (LF) trained at $L=8$. We observe that it indeed stays consistent with zero for both SU(2) and SU(3).
	
\begin{figure}[tbp]
		\centering
		\includegraphics[width=\columnwidth]{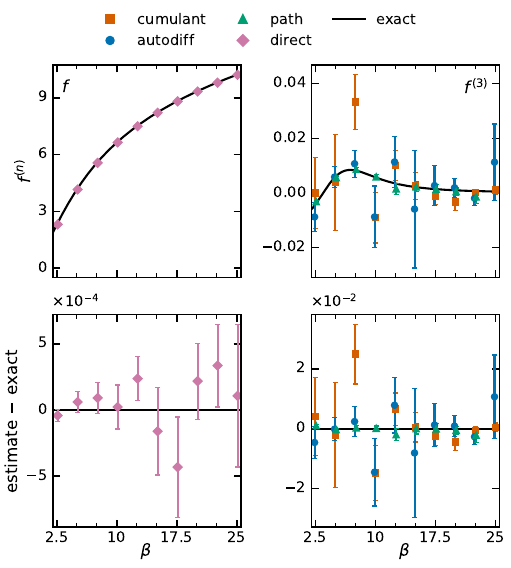}
		\caption{Same as \Cref{fig:derivs} for SU(3), $\beta_1 = 25$: free energy $f$ (left) and its third derivative $f^{(3)}$ (right) at $L = 16$, with networks trained at $L = 8$ and $M = 4096$ paths per coupling.}
		\label{fig:derivs_su3}
	\end{figure}

	\textit{SU(3) free-energy derivatives.}---In \Cref{fig:derivs_su3} we show the SU(3) counterpart of \Cref{fig:derivs}, up to $\beta_1 = 25$. 
	We find a pattern similar to that in the SU(2) case. The path route has the smallest error for $f^{(3)}$. While autodiff has a smaller error than the cumulant estimator at weaker coupling, its error can exceed the cumulant error at stronger coupling because the third derivative of $W_t$ develops a heavy tail. The orders $f^{(1)}$ and $f^{(2)}$ are shown in the Supplement~\cite{supp}, where again the path route has the smallest errors.
	
	\begin{figure}[tbp]
		\centering
		\includegraphics[width=\columnwidth]{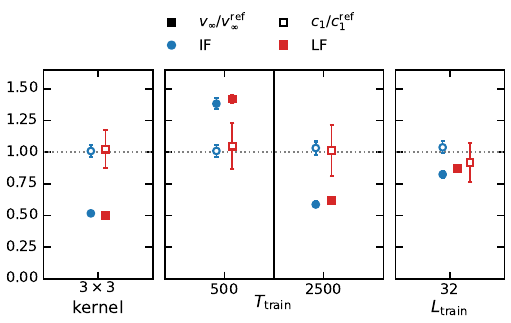}
		\caption{Fit coefficients $v_\infty$ (filled) and $c_1$ (open) of Eq.~\eqref{eq:law} for IF (blue circles) and LF (red squares) in SU(2), $\beta_1 = 10$, at $t = 1$, relative to the networks of the main text ($2\times2$ L-CNN kernel, $T_{\rm train} = 1000$, $L_{\rm train} = 8$). Each panel changes one setting: the kernel (left), $T_{\rm train}$ (middle), and $L_{\rm train}$ (right). Dotted: ratio 1. Error bars: standard errors, propagated through the ratio.}
		\label{fig:levers}
	\end{figure}
	
	\begin{figure*}[t]
		\begin{minipage}[t]{\columnwidth}
			\centering
			\includegraphics[width=\columnwidth]{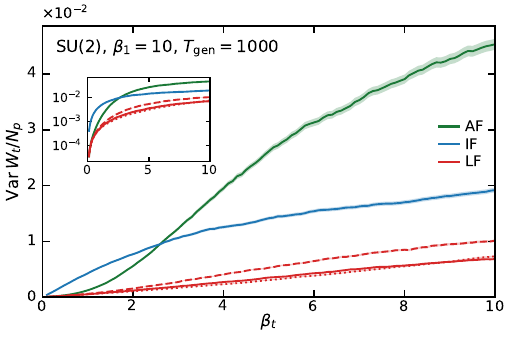}
			\caption{Weight variance per plaquette $\mathrm{Var}\,W_t/N_p$ against the coupling $\beta_t$ along the schedule, from $4096$ paths with $T_{\mathrm{gen}} = 1000$, for SU(2), $\beta_1 = 10$, for the five networks of \Cref{fig:law}. Inset: the same on a log scale. Bands: bootstrap standard errors.}
			\label{fig:varw}
		\end{minipage}\hfill
		\begin{minipage}[t]{\columnwidth}
			\centering
			\includegraphics[width=\columnwidth]{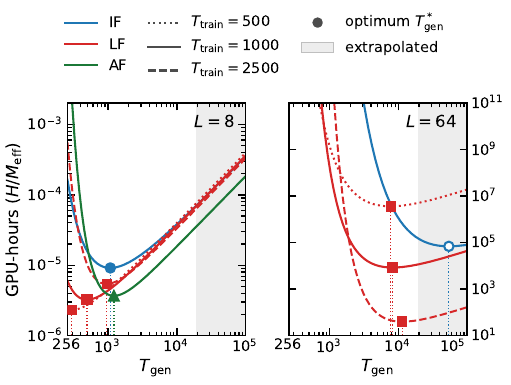}
			\caption{GPU-hours per effective path $H/M_{\rm eff}$ on one RTX 4090 against $T_{\rm gen}$ for SU(2), $\beta_1 = 10$, at $L = 8$ (left) and $64$ (right), from the $L = 8$ three-term fits of Eq.~\eqref{eq:law} for IF, LF, and AF ($T_{\rm train} = 1000$, solid) and LF ($T_{\rm train} = 500$ dotted, $2500$ dashed). Markers: optimum $T^*_{\rm gen}$, open where extrapolated. Shaded: $T_{\rm gen} > 2\times10^4$, beyond the fitted grid. At $L = 64$, AF lies above the vertical range.}
			\label{fig:tgen}
		\end{minipage}
	\end{figure*}
	
	\textit{Network capacity effects.}---Training and network capacity act differently on the two fit coefficients of Eq.~\eqref{eq:law}. The residual $v_\infty = O(\eta^2)$, where $\eta = u - u^\star$ is the deviation of the learned velocity from the exact transport velocity, vanishes for perfect training. The slope $c_1$ instead depends on the size of the drift velocity $u_t^{d}$ in $\mathcal{N}_t$, stays finite even at $u = u^\star$, and changes only at $O(\eta)$~\cite{supp}. Thus, any network change that reduces the transport error $\eta$ should lower $v_\infty$ and leave $c_1$ nearly unchanged.  We test this for IF and LF by changing one network parameter at a time from our reference network with a $2\times2$ L-CNN kernel, $T_{\rm train} = 1000$, and $L_{\rm train} = 8$. \Cref{fig:levers} shows the ratios of $v_\infty$ and $c_1$ to the reference network for both samplers. The coefficients of IF and LF have similar response across all changes. A $3\times3$ kernel raises the network capacity and halves $v_\infty$. Finer training discretization also lowers $v_\infty$, consistent with the $T_{\rm train}$ curves of \Cref{fig:law} (top). Training on a larger lattice, $L_{\rm train} = 32$, lowers it by only $13\%$. In every case $c_1$ stays at its reference value within one standard error. The noise coefficient $c_1$ is reduced instead by moving transport from the drift into the flow layer, see \Cref{fig:law} (bottom) in the main text.
	
	\textit{Variance along the path.}---In \Cref{fig:varw} we show $\mathrm{Var}\,W_t/N_p$ in SU(2) as a function of the coupling $\beta_t$ along the schedule. Each step adds variance from the transport residual and from the noise term of Eq.~\eqref{eq:bridge}. For LF the curve is almost a straight line, so every step adds about the same amount. This suggests that the contributions of different steps are only weakly correlated. IF and AF add most of their variance at small and intermediate $\beta_t$. At large $\beta_t$ the plaquettes are close to the identity, and the target distribution changes little as $\beta_t$ grows. In that case, less density has to be transported per step and their variance grows more slowly.
	
	\textit{Optimal path length.}---Generating $M_{\rm eff}$ effective samples needs $M_{\rm eff}/\mathrm{nESS}$ raw paths, and 
	the time cost of each raw path is proportional to $T_{\rm gen}$. With $\mathrm{nESS}\approx e^{-N_p v}$, the GPU time $H$ per effective sample scales as
	\begin{equation}
		\frac{H}{M_{\rm eff}} \propto T_{\rm gen}\,e^{N_p v(T_{\rm gen})}.
		\label{eq:hours}
	\end{equation}
	
	Short paths raise $v$ through discretization effects in Eq.~\eqref{eq:law}, and the factor $e^{N_p v}$ dominates. Long paths approach $v_\infty$, and the cost grows linearly in $T_{\rm gen}$. The minimum $T^*_{\rm gen}$ lies in between. Because $N_p = L^2$ multiplies $v$ in the exponent, the exponential contribution weighs more at larger $L$, and $T^*_{\rm gen}$ moves to longer paths where $v$ is lower. In \Cref{fig:tgen} this is shown for SU(2) at $\beta_1 = 10$. For LF trained at $T_{\rm train} = 1000$, $T^*_{\rm gen}$ grows from about $500$ at $L = 8$ to about $8000$ at $L = 64$.
	
	IF and LF take nearly the same time per raw path, hence their cost ratio follows from the nESS. For equal effective paths, IF needs $2.8$ times more GPU time at $L = 8$ and $8$ times at $L = 64$. AF skips the drift network and generates a path about $15$ times faster than LF, yet its ten times larger $v_\infty$ outweighs this. LF is cheaper than AF by a factor of $1.1$ at $L = 8$~\cite{supp}.

\clearpage
\onecolumngrid
\setcounter{equation}{0}
\setcounter{figure}{0}
\setcounter{table}{0}
\setcounter{section}{0}
\setcounter{secnumdepth}{2}
\renewcommand{\thesection}{\Alph{section}}
\renewcommand{\thesubsection}{\thesection.\arabic{subsection}}
\makeatletter\renewcommand{\p@subsection}{}\makeatother
\renewcommand{\theequation}{S\arabic{equation}}
\renewcommand{\thefigure}{S\arabic{figure}}
\renewcommand{\thetable}{S\arabic{table}}
\renewcommand{\theHsection}{S.\Alph{section}}
\renewcommand{\theHsubsection}{S.\Alph{section}.\arabic{subsection}}
\renewcommand{\theHequation}{S\arabic{equation}}
\renewcommand{\theHfigure}{S\arabic{figure}}
\renewcommand{\theHtable}{S\arabic{table}}

\begin{center}
	{\large\textbf{Supplemental Material: Flow-assisted controlled transport (FACT):\\generative sampling with differentiable paths}}
\end{center}
\vspace{1em}

\FloatBarrier
	
	In the Letter, we introduce flow-assisted controlled transport (FACT). It instantiates a nonequilibrium sampler that we use to move gauge configurations from the Haar measure at $\beta_0 = 0$ to a target coupling $\beta_1$ along the transport time $t$ with a fixed schedule of intermediate couplings $\beta_t$. Each of the transport's $T$ steps combines a Langevin move with a learned drift and a deterministic flow layer. Both maps are optimized without pre-acquired data by minimizing the mean path log-weight. Since the log-weight $W_t$ reweights the configurations at every intermediate coupling, a single set of paths gives observables and the free energy along the whole schedule, and differentiating $W_t$ with respect to $\beta_t$ gives the free-energy derivatives. In a system with $N_p$ plaquettes, the sampling cost for the final distribution is set by the variance of $W = W_{t=1}$. As we will show below, the variance per plaquette follows
		\begin{equation}
			v(T) \equiv \frac{\mathrm{Var} W}{N_p} = v_\infty + \frac{c_1}{T} + \frac{c_2}{T^2} + O(T^{-3})\,,
		\end{equation}
		with contributions from the error of the learned transport ($v_\infty$), the noise of the stochastic drift ($c_1$), and the finite step size ($c_2$).
	
	In this Supplemental Material, we provide the derivations and numerical tests behind these statements. In Sec.~\ref{sm:law} we show how $W_t$ is computed from the forward and backward processes and expand it in the step size to obtain the variance law. In particular, $v_\infty$ vanishes for exact transport whereas $c_1$ does not, so that $c_1$ is lowered by moving transport from the drift into the flow layer rather than by better training. In Sec.~\ref{sm:weights} we specify the networks, whose locality allows them to be applied to larger lattices, detail their training, and describe the generation of paths. For the remaining sections, we test the claims of the Letter in SU(2) and SU(3). To begin with, in Sec.~\ref{sm:validation} we compare three estimators of the free-energy derivatives with the exact solution. Furthermore, in Sec.~\ref{sm:fits} we attribute each coefficient of the variance law to its source by comparing samplers with and without drift network and flow layer. Moreover, in Sec.~\ref{sm:efficiency} we argue that the variance per plaquette $v(T)$ is intensive and derive the resulting volume scaling of the effective sample size. Lastly, in Sec.~\ref{sm:hours} we turn this into the cost per effective sample and the optimal path length.

	\setcounter{equation}{0}
\counterwithin*{equation}{section}
\renewcommand{\theequation}{\thesection\arabic{equation}}
\renewcommand{\theHequation}{S.\thesection.\arabic{equation}}

\section{Path weight and variance scaling law}
	\label{sm:law}
	
	In this section we derive the path log-weight $W_t$ of FACT and the law that governs its variance. The variance matters because the more $W_t$ fluctuates across paths, the fewer paths carry substantial weight after reweighting. We define the forward and backward processes in Sec.~\ref{sm:process} and obtain the exact $W_t$ as their log-ratio in Sec.~\ref{sm:pathweight}. This exact expression is a sum over $T$ steps in which the error of the learned transport, the noise of the stochastic moves, and the finite step size are entangled. They differ, however, in how they scale with the step size. Accordingly, in Sec.~\ref{sm:bridge} we expand $W_t$ in $\Delta t = 1/T$, which separates an integrated transport residual from a noise term of the stochastic moves, up to an $O(\Delta t)$ remainder. In Sec.~\ref{sm:vinf} we show that the variance of the residual has a finite limit for $T\to\infty$ that stems only from the error of the learned transport, and in Sec.~\ref{sm:bslope} that the variance of the noise term falls as $1/T$. Sec.~\ref{sm:threeterm} combines both into the three-term variance law.
	
	\subsection{Forward and backward processes}
	\label{sm:process}
	
	To begin with, we restate the path of the distribution taken in the Letter. To that end, we consider $\mathrm{SU}(N)$ gauge links $U_\mu(x)$ on a periodic $L\times L$ lattice with $N_p = L^2$ plaquettes $U_p$ (we drop the $x,\mu$ labels from $U$ throughout). The sampler follows the path of distributions
	\begin{equation}
		\pi_t(U) = \frac{e^{-S_t(U)}}{Z_t}, \qquad
		S_t(U) = \frac{\beta_t}{N}\sum_p \mathrm{Re}\,\mathrm{tr}\,\left(\id - U_p\right), \qquad
		Z_t = \int dU\,e^{-S_t(U)},
		\label{sm:eq:target}
	\end{equation}
	where $dU$ is the normalized Haar measure. The coupling is raised linearly in $T$ steps from the Haar prior at $\beta_0 = 0$ to a fixed coupling $\beta_1$,
	\begin{equation}
		\beta_t = t\beta_1, \qquad t_k = k\Delta t, \qquad \Delta t = \frac1T, \qquad k = 0,\dots,T.
		\label{sm:eq:schedule}
	\end{equation}
	As described in the Letter, we now aim to construct transport maps that ensure that we can compute observables with respect to the distributions $\pi_t$ along the path. To that end, FACT considers the forward and backward path along $t$ whose dynamics and conceptual content are described below.
	
	\textit{Forward process.}---Each forward step consists of a stochastic Langevin move followed by a deterministic flow layer $\Phi_k$. In step $k$ the links $U_k$ are updated via
	\begin{equation}
		U_{k+1} = \Phi_k(\tilde{U}_k) \qquad \text{with} \qquad \tilde{U}_k = e^{\mathrm{i}\alpha_k^a\tau^a}U_k,
		\label{sm:eq:forward}
	\end{equation}
	where $\tau^a$ are the generators, normalized by $\mathrm{tr}\,\tau^a\tau^b = \tfrac12\delta^{ab}$, and $\tilde{U}_k$ is the configuration right after the Langevin move and before the flow transformation. The Langevin increment is
	\begin{equation}
		\alpha_k = \mu^F_k + s_k\,\xi_k \qquad \text{with} \qquad s_k = \sigma(t_k)\sqrt{\Delta t}, \qquad \xi_k \sim \mathcal{N}(0,I),
		\label{sm:eq:increment}
	\end{equation}
	and its width follows the log-linear noise schedule
	\begin{equation}
		\sigma(t) = \sigma_0\left(\sigma_1/\sigma_0\right)^{t},
		\label{sm:eq:sigma}
	\end{equation}
	where the values of the endpoints $\sigma_0, \sigma_1$ are determined during the training stage. The forward mean is
	\begin{equation}
		\mu^F_k = K^F_{t_k}(U_k)\,\Delta t \qquad \text{with} \qquad K^F_t = K^S_t + u_t^d,
		\label{sm:eq:drifts}
	\end{equation}
	where $u_t^d$ is the learned drift velocity and
	\begin{equation}
		K^S_t(U) = -\tfrac12\sigma^2(t)\,\nabla S_t(U)
		\label{sm:eq:K0}
	\end{equation}
	is the Langevin drift, fixed by the Wilson action. The flow layer moves the links with a second learned velocity $u_t^f$ and changes the volume element by its Jacobian $J_{\Phi_k}$,
	\begin{equation}
		\Phi_k(\tilde{U}_k) = e^{\mathrm{i}\Delta t\,u^{f,a}_{t_k}\tau^a}\,\tilde{U}_k + O(\Delta t^2), \qquad
		\ell_k = \log\bigl|\det J_{\Phi_k}(\tilde{U}_k)\bigr|.
		\label{sm:eq:flowvel}
	\end{equation}
	The $O(\Delta t^2)$ term in Eq.~\eqref{sm:eq:flowvel} reflects the discretization error when viewing $\Phi_k$ as a finite step of an underlying continuous-time flow. To leading order in $\Delta t$, $\Phi_k$ therefore moves the links along $u_t^f$ on the same footing as the drift $u_t^d$, so that the total transport velocity is
	\begin{equation}
		u_t = u_t^d + u_t^f.
		\label{sm:eq:utotal}
	\end{equation}
	
	\textit{Backward process.}---The backward process retraces the step in reverse order. It first inverts the flow layer and then undoes the Langevin move with the same increment $\alpha_k$,
	\begin{equation}
		\tilde{U}_k = \Phi_k^{-1}(U_{k+1}), \qquad
		U_k = e^{-\mathrm{i}\alpha_k^a\tau^a}\,\tilde{U}_k.
		\label{sm:eq:backward}
	\end{equation}
	The reverse increment $-\alpha_k$ is assigned the probability of a Gaussian of the same width $s_k$, centered at the backward mean
	\begin{equation}
		\mu^B_k = K^B_{t_{k+1}}(U_{k+1})\,\Delta t \qquad \text{with} \qquad K^B_t = K^S_t - u_t^d.
		\label{sm:eq:bdrift}
	\end{equation}
	At the same configuration $U$ and time $t$, Eqs.~\eqref{sm:eq:drifts}, \eqref{sm:eq:K0}, and~\eqref{sm:eq:bdrift} satisfy the Nelson relation~\cite{nelson1966derivation},
	\begin{equation}
		K^F_t + K^B_t = 2K^S_t = -\sigma^2(t)\,\nabla S_t.
		\label{sm:eq:ksum}
	\end{equation}
	The networks that parametrize $u_t^d$ and $\Phi_k$ are described in Sec.~\ref{sm:arch}.
	
	\subsection{Path weight}
	\label{sm:pathweight}
	
	Having fixed the dynamics of the forward and backward paths, we now derive the path weights along the transport. In particular, the forward and backward transition densities of the Langevin move follow from Eqs.~\eqref{sm:eq:increment}, \eqref{sm:eq:backward}, and~\eqref{sm:eq:bdrift},
	\begin{equation}
		q_F(\tilde{U}_k|U_k) = \frac{\mathcal{N}(\alpha_k;\mu^F_k,s_k^2)}{J(\alpha_k)}, \qquad
		q_B(U_k|\tilde{U}_k) = \frac{\mathcal{N}(-\alpha_k;\mu^B_k,s_k^2)}{J(-\alpha_k)},
		\label{sm:eq:kernels}
	\end{equation}
	where $\mathcal{N}$ is the normal distribution and $J(\alpha)$ is the Jacobian of the exponential map from $\mathfrak{su}(N)$ to $\mathrm{SU}(N)$. Because the Haar measure is invariant under inversion,
	\begin{equation}
		J(-\alpha) = J(\alpha),
		\label{sm:eq:jacinv}
	\end{equation}
	and the group Jacobians cancel step by step in $q_F/q_B$. The normalizations of the two Gaussians cancel as well, since both have width $s_k$. Pushing $\tilde{U}_k$ forward through $\Phi_k$ divides the transition density by $|\det J_{\Phi_k}(\tilde{U}_k)| = e^{\ell_k}$, so multiplying over the $K$ steps up to time $t_K = t$ gives the unnormalized forward and backward path densities
	\begin{equation}
		P_F = e^{-S_0(U_0)}\prod_{k=0}^{K-1} q_F(\tilde{U}_k|U_k)\,e^{-\ell_k}, \qquad
		P_B = e^{-S_t(U_K)}\prod_{k=0}^{K-1} q_B(U_k|\tilde{U}_k),
		\label{sm:eq:pathdens}
	\end{equation}
	where $U_0$ and $U_K$ are the configurations at $t_0 = 0$ and $t_K = t$. For the Haar prior at $\beta_0 = 0$,
	\begin{equation}
		S_0(U_0) = 0, \qquad Z_0 = \int dU_0 = 1.
		\label{sm:eq:prior}
	\end{equation}
	Taking the log-ratio gives the path log-weight
	\begin{equation}
		W_t = \log\frac{P_F}{P_B} = \sum_{k=0}^{K-1}\Bigl(\log\frac{q_F}{q_B}\bigg|_k - \ell_k\Bigr) + S_t(U_K), \qquad	
		\log\frac{q_F}{q_B}\bigg|_k = \frac{\|\alpha_k + \mu^B_k\|^2 - \|\alpha_k - \mu^F_k\|^2}{2s_k^2},
		\label{sm:eq:logratio}
	\end{equation}
	which is Eq.~(9) of the main text. Integrating $e^{-W_t}$ against $P_F$ yields the partition function, and reweighting gives the exact expectation value of any observable $\mathcal{O}$ at every intermediate coupling,
	\begin{equation}
		\mathbb{E}_F\bigl[e^{-W_t}\bigr] = \int \Bigl(\prod_{k=0}^{K} dU_k\Bigr)\, P_B = Z_t, \qquad
		\langle\mathcal{O}\rangle_{\pi_t} = \frac{\mathbb{E}_F\bigl[e^{-W_t}\,\mathcal{O}(U_K)\bigr]}{\mathbb{E}_F\bigl[e^{-W_t}\bigr]}.
		\label{sm:eq:reweight}
	\end{equation}
	Note that on a compact group, multiple different increments can lead to the same link and the full transition density is a wrapped Gaussian that sums over all of them. For small step sizes the sampled increment $\alpha_k$ gives the dominant contribution, and Eq.~\eqref{sm:eq:kernels} keeps only this term, as the remaining terms are exponentially small. This does not introduce a bias in Eq.~\eqref{sm:eq:reweight}, since $W_t$ is the density ratio of the increments drawn in the algebra, for which $\mathbb{E}_F[e^{-W_t}] = Z_t$ holds exactly.
	
	With the normalized path distributions $\mathcal{P}_F = P_F$ (as $Z_0 = 1$) and $\mathcal{P}_B = P_B/Z_t$, the mean log-weight obeys
	\begin{equation}
		\mathbb{E}_F[W_t] + \log Z_t = D_{\mathrm{KL}}(\mathcal{P}_F\,\Vert\,\mathcal{P}_B) \ge 0,
		\label{sm:eq:klbound}
	\end{equation}
	which justifies the training loss
	\begin{equation}
		\mathcal{L} = \mathbb{E}_F[W], \qquad W \equiv W_1.
		\label{sm:eq:loss}
	\end{equation}
	
	\subsection{Small-step expansion of the path weight}
	\label{sm:bridge}
	
	As stated above, the exact log-weight of Eq.~\eqref{sm:eq:logratio} is a sum over $T$ steps in which the error of the learned transport, the noise of the stochastic moves, and the finite step size are entangled. To separate them, we expand each step in the step size $\Delta t = 1/T$. Per step we keep all terms up to $O(\Delta t)$, since summed over the $T$ steps these give finite contributions, whereas higher orders leave an $O(\Delta t)$ remainder. The result, Eq.~\eqref{sm:eq:bridge}, writes $W_t$ as the time integral of the transport residual $R_t$, which measures how well the learned velocity carries the ensemble along $\pi_t$, see Sec.~\ref{sm:vinf}, plus a noise term $\mathcal{N}_t$ generated by the stochastic moves, see Sec.~\ref{sm:bslope}. The derivation proceeds in four steps: the Langevin move, the flow layer, the sum over steps, and the continuum limit.
	
	\textit{Langevin step.}---Recall from Eq.~\eqref{sm:eq:increment} that the noise width per step is $s_k = \sigma(t_k)\sqrt{\Delta t} = O(\Delta t^{1/2})$, so that the increment of the Langevin move is $\alpha_k = s_k\xi_k + O(\Delta t)$, and all fields and derivatives are evaluated at $(U_k, t_k)$ unless stated otherwise. From Eq.~\eqref{sm:eq:increment},
	\begin{equation}
		\alpha_k - \mu^F_k = s_k\xi_k, \qquad
		\alpha_k + \mu^B_k = s_k\xi_k + (\mu^F_k + \mu^B_k),
		\label{sm:eq:incsub}
	\end{equation}
	and inserting both into Eq.~\eqref{sm:eq:logratio} gives
	\begin{equation}
		\log\frac{q_F}{q_B}\bigg|_k = \frac{\|s_k\xi_k + (\mu^F_k + \mu^B_k)\|^2 - \|s_k\xi_k\|^2}{2s_k^2}
		= \frac{\xi_k\cdot(\mu^F_k + \mu^B_k)}{s_k} + \frac{\|\mu^F_k + \mu^B_k\|^2}{2s_k^2}.
		\label{sm:eq:logratio_xi}
	\end{equation}
	Since $\tilde{U}_k$ shifts $U_k$ by $\alpha_k = O(\Delta t^{1/2})$, while $\Phi_k$ shifts $\tilde{U}_k$ by $O(\Delta t)$ and $t_{k+1} - t_k = \Delta t$, the backward drift can be expanded around $(U_k, t_k)$ as
	\begin{equation}
		K^B_{t_{k+1}}(U_{k+1}) = K^B_{t_k}(U_k) + (\nabla K^B_{t_k})\,\alpha_k + O(\Delta t).
		\label{sm:eq:KBexp}
	\end{equation}
	Adding $\mu^F_k = K^F_{t_k}(U_k)\,\Delta t$ and $\mu^B_k = K^B_{t_{k+1}}(U_{k+1})\,\Delta t$, and substituting $K^B_t = K^S_t - u_t^d$ [Eq.~\eqref{sm:eq:bdrift}] and $K^F_t + K^B_t = 2K^S_t$ [Eq.~\eqref{sm:eq:ksum}], gives
	\begin{equation}
		\begin{aligned}
			\mu^F_k + \mu^B_k &= \Delta t\,\bigl[K^F_{t_k}(U_k) + K^B_{t_k}(U_k) + (\nabla K^B_{t_k})\,\alpha_k\bigr] + O(\Delta t^2)\\
			&= \Delta t\,\bigl[2K^S_{t_k} + (\nabla K^S_{t_k})\,\alpha_k - (\nabla u^d_{t_k})\,\alpha_k\bigr] + O(\Delta t^2)\\
			&= -s_k^2\nabla S_{t_k} - \tfrac12 s_k^3(\nabla^2 S_{t_k})\,\xi_k - \Delta t\,s_k(\nabla u^d_{t_k})\,\xi_k + O(\Delta t^2)\,.
		\end{aligned}
		\label{sm:eq:musum}
	\end{equation}
	
	Inserting Eq.~\eqref{sm:eq:musum} into Eq.~\eqref{sm:eq:logratio_xi} for the step log-ratio gives
	\begin{equation}
		\begin{aligned}
			\log\frac{q_F}{q_B}\bigg|_k &= -s_k\,\xi_k\cdot\nabla S_{t_k} - \tfrac12 s_k^2\,\xi_k^\top(\nabla^2 S_{t_k})\,\xi_k + \tfrac12 s_k^2\|\nabla S_{t_k}\|^2 - \Delta t\,\xi_k^\top(\nabla u^d_{t_k})\,\xi_k + O(\Delta t^{3/2})\\
			&= -\bigl[S_{t_k}(\tilde{U}_k) - S_{t_k}(U_k)\bigr] + \Delta t\,\bigl[u^d_{t_k}\cdot\nabla S_{t_k} - \xi_k^\top(\nabla u^d_{t_k})\,\xi_k\bigr] + O(\Delta t^{3/2}),
		\end{aligned}
		\label{sm:eq:steplr}
	\end{equation}
	where in the second line we used the expansion of the action along the Langevin move,
	\begin{equation}
		S_{t_k}(\tilde{U}_k) - S_{t_k}(U_k) = s_k\,\xi_k\cdot\nabla S_{t_k} + \tfrac12 s_k^2\,\xi_k^\top(\nabla^2 S_{t_k})\,\xi_k - \tfrac12 s_k^2\|\nabla S_{t_k}\|^2 + \Delta t\,u^d_{t_k}\cdot\nabla S_{t_k} + O(\Delta t^{3/2}).
		\label{sm:eq:actiondiff}
	\end{equation}
	This concludes the expansion of the Langevin move, whose contribution to the path weight is given by Eq.~\eqref{sm:eq:steplr}. Its first term is minus the change of the action along the move at fixed coupling. Summed over the steps, these terms leave only the accumulated change of the action with the coupling, see Eq.~\eqref{sm:eq:telescope}. For plain annealing, $u^d = 0$, this is the entire path weight, and its variance grows the further the ensemble lags behind $\pi_t$. The second term is the contribution of the learned drift. Its transport term $u^d\cdot\nabla S$ and its divergence, which enters in the form $\xi_k^\top(\nabla u^d)\,\xi_k$ with mean $\nabla\cdot u^d$, allow the drift to compensate these fluctuations, see Sec.~\ref{sm:vinf}, while the fluctuations of $\xi_k^\top(\nabla u^d)\,\xi_k$ form the noise term $\mathcal{N}_t$.
	
	\textit{Flow step.}---The flow layer moves the links by $\Delta t\,u^f_{t_k}$ [Eq.~\eqref{sm:eq:flowvel}]. Its Jacobian $J_{\Phi_k} = I + \Delta t\,\nabla u^f_{t_k} + O(\Delta t^2)$ gives a deterministic leading-order log-Jacobian,
	\begin{equation}
		\ell_k = \log\bigl|\det J_{\Phi_k}\bigr| = \Delta t\,\nabla\cdot u^f_{t_k} + O(\Delta t^2),
		\label{sm:eq:logjac}
	\end{equation}
	and the action changes by
	\begin{equation}
		S_{t_k}(U_{k+1}) - S_{t_k}(\tilde{U}_k) = \Delta t\,u^f_{t_k}\cdot\nabla S_{t_k} + O(\Delta t^{3/2}).
		\label{sm:eq:flowaction}
	\end{equation}
	
	\textit{Combining flow and Langevin step.}---Combining Eqs.~\eqref{sm:eq:steplr}, \eqref{sm:eq:logjac}, and~\eqref{sm:eq:flowaction} leads us to
	\begin{equation}
		\log\frac{q_F}{q_B}\bigg|_k - \ell_k = -\bigl[S_{t_k}(U_{k+1}) - S_{t_k}(U_k)\bigr]
		+ \Delta t\,\bigl[u_{t_k}\cdot\nabla S_{t_k} - \nabla\cdot u_{t_k}\bigr]
		- \Delta t\,\bigl[\xi_k^\top(\nabla u^d_{t_k})\,\xi_k - \nabla\cdot u^d_{t_k}\bigr] + O(\Delta t^{3/2}),
		\label{sm:eq:summand}
	\end{equation}
	with the total velocity $u$ of Eq.~\eqref{sm:eq:utotal}. This already summarizes an important step in the small-step expansion. What is left now is the relation to the path weight, which accumulates those contributions. To that end, summing over $t_k < t$ and substituting this expression into Eq.~\eqref{sm:eq:logratio} leads to
	\begin{equation}
		\begin{aligned}
			W_t &= S_t(U_K) - \sum_{t_k<t}\bigl[S_{t_k}(U_{k+1}) - S_{t_k}(U_k)\bigr]\\
			&\quad + \sum_{t_k<t}\Delta t\,\bigl[u_{t_k}\cdot\nabla S_{t_k} - \nabla\cdot u_{t_k}\bigr](U_k)
			- \sum_{t_k<t}\Delta t\,\bigl[\xi_k^\top(\nabla u^d_{t_k})\,\xi_k - \nabla\cdot u^d_{t_k}\bigr] + O(\Delta t).
		\end{aligned}
		\label{sm:eq:wsum}
	\end{equation}
	Per-step $O(\Delta t^{3/2})$ terms are odd in $\xi_k$ and have zero conditional mean, so their sum has standard deviation $O(\Delta t)$ and joins the even $O(\Delta t^2)$ terms, which summed over $T$ steps also give an $O(\Delta t)$ remainder. The action differences telescope across the trajectory, and expanding them gives
	\begin{equation}
		\begin{aligned}
			S_t(U_K) - \sum_{t_k<t}\bigl[S_{t_k}(U_{k+1}) - S_{t_k}(U_k)\bigr]
			&= \sum_{t_k<t}\bigl[S_{t_{k+1}} - S_{t_k}\bigr](U_{k+1})\\
			&= \sum_{t_k<t}\Delta t\,\partial_{t_k}S_{t_k}(U_{k+1}) + O(\Delta t)
			= \sum_{t_k<t}\Delta t\,\partial_{t_k}S_{t_k}(U_k) + O(\Delta t).
		\end{aligned}
		\label{sm:eq:telescope}
	\end{equation}
	Substituting Eq.~\eqref{sm:eq:telescope} into Eq.~\eqref{sm:eq:wsum} gives
	\begin{equation}
		W_t = \sum_{t_k<t}\Delta t\,R_{t_k}[u](U_k) + \mathcal{N}_t + O(\Delta t),
		\label{sm:eq:discrete}
	\end{equation}
	which is the final expression for the path weight in this expansion. Here, we use the transport residual $R_{t'}[u]$ and the stochastic noise term $\mathcal{N}_t$,
	\begin{equation}
		R_{t'}[u] = \partial_{t'}S_{t'} + u_{t'}\cdot\nabla S_{t'} - \nabla\cdot u_{t'}, \qquad\qquad
		\mathcal{N}_t = -\sum_{t_k<t}\Bigl[\xi_k^\top(\nabla u^d_{t_k})\,\xi_k - \nabla\cdot u^d_{t_k}\Bigr]\Delta t.
		\label{sm:eq:residual}
	\end{equation}
	Both $u^d$ and $u^f$ contribute to $R_{t'}[u]$, whereas only the stochastic drift $u^d$ enters $\mathcal{N}_t$. Replacing the Riemann sum in Eq.~\eqref{sm:eq:discrete} by an integral introduces an $O(\Delta t)$ error,
	\begin{equation}
		\sum_{t_k<t}\Delta t\,R_{t_k}[u](U_k) - \int_0^t R_{t'}[u](U_{t'})\,dt'
		= -\sum_{t_k<t}\int_{t_k}^{t_{k+1}}\bigl(R_{t'} - R_{t_k}\bigr)[u](U_k)\,dt' = O(\Delta t),
		\label{sm:eq:riemann}
	\end{equation}
	yielding Eq.~(14) of the main text,
	\begin{equation}
		W_t = \int_0^t R_{t'}[u](U_{t'})\,dt' + \mathcal{N}_t + O(\Delta t).
		\label{sm:eq:bridge}
	\end{equation}
	With Eq.~\eqref{sm:eq:bridge}, the path weight is written as a time integral over the transport residual plus a noise term, so that its variance can be dissected into contributions of clear origin. We treat them one by one. In Sec.~\ref{sm:vinf} we relate the transport residual to the continuity equation and show that its variance stems only from the error of the learned transport. In Sec.~\ref{sm:bslope} we compute the variance of the noise term, which decreases as $1/T$. Finally, in Sec.~\ref{sm:threeterm} we combine both, together with the $O(\Delta t)$ remainder, into the three-term variance law.
	
	\subsection{Residual term \texorpdfstring{$v_\infty(t)$}{v\_inf(t)}}
	\label{sm:vinf}
	
	The residual $R_t[u]$ measures how accurately the transport velocity $u_t = u^d_t + u^f_t$ satisfies the continuity equation for $\pi_t = e^{-S_t}/Z_t$,
	\begin{equation}
		\partial_t\pi_t + \nabla\cdot(\pi_t u_t) = 0.
		\label{sm:eq:conteq}
	\end{equation}
	Differentiating $\pi_t = e^{-S_t}/Z_t$,
	\begin{equation}
		\partial_t\pi_t = -\pi_t\Bigl(\partial_t S_t + \frac{d\log Z_t}{dt}\Bigr), \qquad
		\nabla\cdot(\pi_t u_t) = \pi_t\bigl(\nabla\cdot u_t - u_t\cdot\nabla S_t\bigr),
		\label{sm:eq:pider}
	\end{equation}
	and adding the two terms gives
	\begin{equation}
		\partial_t\pi_t + \nabla\cdot(\pi_t u_t) = -\pi_t\Bigl(R_t[u] + \frac{d\log Z_t}{dt}\Bigr).
		\label{sm:eq:continuity}
	\end{equation}
	An exact solution $u^\star$ of Eq.~\eqref{sm:eq:conteq} therefore satisfies
	\begin{equation}
		R_t[u^\star] = -\frac{d\log Z_t}{dt}, \qquad
		\int_0^t R_{t'}[u^\star]\,dt' = -\log Z_t
		\label{sm:eq:exactR}
	\end{equation}
	on every configuration, so the integral has zero variance. A trained velocity $u = u^\star + \eta$ with training velocity error $\eta$ gives
	\begin{equation}
		R_t[u^\star + \eta] = -\frac{d\log Z_t}{dt} - \frac{\nabla\cdot(\pi_t\,\eta_t)}{\pi_t}.
		\label{sm:eq:residualerror}
	\end{equation}
	Since $-d\log Z_t/dt$ is independent of the gauge links, all path-to-path variance of $I_t = \int_0^t R_{t'}\,dt'$ comes from the velocity error $\eta$. Writing this variance per plaquette (anticipating the volume intensivity shown in Sec.~\ref{sm:intensive}),
	\begin{equation}
		\mathrm{Var}\,I_t = \mathrm{Var}\int_0^t \frac{\nabla\cdot(\pi_{t'}\,\eta_{t'})}{\pi_{t'}}\,dt' = N_p\,v_\infty(t) = O(\eta^2),
		\label{sm:eq:vinf}
	\end{equation}
	defines the $T \to \infty$ residual variance per plaquette $v_\infty(t)$. Because the integrand is linear in $\eta$, its variance scales as $\eta^2$. In terms of the two-time covariance, Eq.~\eqref{sm:eq:vinf} reads
	\begin{equation}
		N_p\,v_\infty(t) = 2\int_0^t dt'\int_{t'}^t dt''\, \mathrm{Cov}(R_{t'}, R_{t''}).
		\label{sm:eq:twotime}
	\end{equation}
	When the residual decorrelates faster than $\mathrm{Var}\,R_{t'}$ varies along the schedule, pulling $\mathrm{Var}\,R_{t'}$ out of the inner integral gives the Green--Kubo approximation~\cite{green1954markoff,kubo1957statistical},
	\begin{equation}
		v_\infty(t) \approx \frac{2}{N_p}\int_0^t \tau_{t'}\,\mathrm{Var}\,R_{t'}\,dt', \qquad
		\tau_{t'} = \int_{t'}^t \mathrm{Corr}(R_{t'}, R_{t''})\,dt'',
		\label{sm:eq:vinfgk}
	\end{equation}
	where $\tau_{t'}$ is the integrated autocorrelation time of $R_{t'}$. Thus $v_\infty(t)$ decreases as the links decorrelate along the path. When Langevin noise dominates decorrelation, the diffusion rate $\sigma^2(t')$ sets the relaxation timescale,
	\begin{equation}
		\tau_{t'} \propto \frac{1}{\sigma^2(t')}.
		\label{sm:eq:tausigma}
	\end{equation}
	
	\subsection{Stochastic noise term and the slope \texorpdfstring{$c_1(t)$}{c1(t)}}
	\label{sm:bslope}
	
	In Eq.~\eqref{sm:eq:residual}, $\xi_k^\top(\nabla u^d_{t_k})\xi_k$ is a one-sample Hutchinson trace estimator~\cite{hutchinson1989estimator} of $\nabla\cdot u^d_{t_k}$. For $\xi \sim \mathcal{N}(0,I)$ and any matrix $A$, the quadratic form has mean and variance
	\begin{equation}
		\mathbb{E}\bigl[\xi^\top A\,\xi\bigr] = \mathrm{tr}\,A, \qquad
		\mathrm{Var}\bigl[\xi^\top A\,\xi\bigr] = 2\|A_{\mathrm{sym}}\|_F^2,
		\label{sm:eq:hutch}
	\end{equation}
	where $A_{\mathrm{sym}}$ is the symmetric part of $A$ and $\|A\|_F^2 = \sum_{ij}A_{ij}^2$ its squared Frobenius norm. Each summand of $\mathcal{N}_t$ therefore has zero conditional mean given the path up to step $k$, so distinct steps are uncorrelated. Summing step variances and replacing the sum by an integral with $\Delta t = 1/T$ gives
	\begin{equation}
		\begin{aligned}
			\mathrm{Var}\,\mathcal{N}_t &= \sum_{t_k<t}\Delta t^2\,\mathbb{E}\Bigl[\bigl(\xi_k^\top(\nabla u^d_{t_k})\,\xi_k - \nabla\cdot u^d_{t_k}\bigr)^2\Bigr]
			= \sum_{t_k<t}\Delta t^2\;2\,\mathbb{E}\bigl[\|(\nabla u^d_{t_k})_{\mathrm{sym}}\|_F^2\bigr]\\
			&= \frac{1}{T}\int_0^t 2\,\mathbb{E}\bigl[\|(\nabla u^d_{t'})_{\mathrm{sym}}\|_F^2\bigr]\,dt' + O(T^{-2}).
		\end{aligned}
		\label{sm:eq:varN}
	\end{equation}
	At leading order in $1/T$, Eq.~\eqref{sm:eq:varN} defines the noise coefficient $c_{1,N}(t)$, which gives the main contribution to the $1/T$ slope $c_1(t)$ in Eq.~\eqref{sm:eq:law}:
	\begin{equation}
		\mathrm{Var}\,\mathcal{N}_t = \frac{N_p\,c_{1,N}(t)}{T}, \qquad
		c_{1,N}(t) = \frac{2}{N_p}\int_0^t \mathbb{E}\bigl[\|(\nabla u^d_{t'})_{\mathrm{sym}}\|_F^2\bigr]\,dt'.
		\label{sm:eq:bN}
	\end{equation}
	
	Eq.~\eqref{sm:eq:bN} explains why training capacity and the flow layer control different terms of the variance. The coefficient $c_{1,N}(t)$ depends only on the symmetric Jacobian of $u^d$, with no explicit factor of $\sigma(t)$. Expanding around the converged drift $u^{d\star}$ gives
	\begin{equation}
		u^d = u^{d\star} + \eta^d, \qquad
		c_{1,N}(t) = c_{1,N}[u^{d\star}] + O(\eta^d).
		\label{sm:eq:c1exp}
	\end{equation}
	Raising network capacity or $T_{\mathrm{train}}$ shrinks $\eta$ and reduces $v_\infty(t) = O(\eta^2)$, yet $c_{1,N}(t)$ stays near $c_{1,N}[u^{d\star}]$ (see End Matter, Fig.~8). Lowering $c_1(t)$ instead requires moving transport out of the stochastic drift $u^d$ and into the deterministic flow $\Phi_k$, whose Jacobian enters $W_t$ through $-\ell_k$ without Hutchinson noise and drops out altogether when $u^d = 0$.
	
	\subsection{Three-term variance scaling law}
	\label{sm:threeterm}
	
	We write Eq.~\eqref{sm:eq:bridge} as
	\begin{equation}
		W_t = I_t + \mathcal{N}_t + \mathcal{E}_t, \qquad
		I_t = \int_0^t R_{t'}\,dt', \qquad
		\mathcal{E}_t = O(\Delta t),
		\label{sm:eq:threeparts}
	\end{equation}
	where $\mathcal{E}_t$ collects the discretization remainders. Expanding the variance of the sum gives
	\begin{equation}
		\begin{aligned}
			\mathrm{Var}\,W_t &= \mathrm{Var}\,I_t + \mathrm{Var}\,\mathcal{N}_t + 2\,\mathrm{Cov}(I_t,\mathcal{N}_t) + 2\,\mathrm{Cov}(I_t,\mathcal{E}_t) + O(T^{-2})\\
			&= N_p\Bigl(v_\infty(t) + \frac{c_1(t)}{T} + \frac{c_2(t)}{T^2}\Bigr) + O(T^{-3}) = N_p v(T,t).
		\end{aligned}
		\label{sm:eq:law}
	\end{equation}
	Evaluating Eq.~\eqref{sm:eq:law} at $t = 1$ gives $v(T) = v(T,1)$ in Eq.~(13) of the main text. When $R_t \neq 0$, the cross-covariances $\mathrm{Cov}(I_t,\mathcal{N}_t)$ and $\mathrm{Cov}(I_t,\mathcal{E}_t)$ enter at $O(1/T)$ and shift $c_1(t)$ slightly from $c_{1,N}(t)$, while $c_2(t)$ has terms at $O(T^{-2})$. Why factoring out $N_p$ makes $v(T,t)$, $v_\infty(t)$, $c_1(t)$, and $c_2(t)$ intensive is shown in Sec.~\ref{sm:intensive}.
	
	\FloatBarrier
	\section{Network architecture, training, and generation}
	\label{sm:weights}
	
\begin{figure}[tbp]
		\centering
		\begin{tikzpicture}[font=\footnotesize, >={Stealth[length=2mm]},
			bar/.style={draw=#1!70!black, fill=#1!15, rounded corners=1.5pt, minimum height=6mm, align=center, inner sep=2pt},
			lab/.style={font=\scriptsize, align=center},
			shp/.style={font=\scriptsize, text=black!65},
			merge/.style={draw, circle, fill=white, inner sep=0.6pt, font=\scriptsize}]
			\definecolor{augblue}{HTML}{4C72B0}
			\definecolor{flowred}{HTML}{C44E52}
			\newcommand{\fblock}[6]{%
				\fill[#6!55] (#1,#2) rectangle ++(#3,#4);
				\fill[#6!80!black] (#1+#3,#2) -- ++(#5,#5) -- ++(0,#4) -- ++(-#5,-#5) -- cycle;
				\fill[#6!35] (#1,#2+#4) -- ++(#5,#5) -- ++(#3,0) -- ++(-#5,-#5) -- cycle;
				\draw[#6!60!black] (#1,#2) rectangle ++(#3,#4)
				(#1+#3,#2) -- ++(#5,#5) -- ++(0,#4) -- ++(-#5,-#5)
				(#1,#2+#4) -- ++(#5,#5) -- ++(#3,0);}
			\tikzset{panel/.style={draw=black!30, fill=black!2, rounded corners=3pt}}
			\draw[panel] (-3.3,-0.75) rectangle (13.7,3.95);
			\draw[panel] (-3.3,-4.45) rectangle (13.7,-1.0);
			\node[font=\scriptsize\itshape, anchor=west] at (-3.2,3.65) {drift network $u^d_t$};
			\node[bar=orange] (dn) at (4.75,3.0) {Dense $256\to16$};
			\node[bar=orange, left=9mm of dn] (ff) {Fourier features};
			\node[draw, circle, inner sep=1.5pt, left=5mm of ff] (t) {$t$};
			\draw[->] (t) -- (ff);
			\draw[->] (ff) -- node[above, shp] {$256$} (dn);
			\fblock{-2.8}{0.0}{0.24}{1.6}{0.35}{gray}
			\node[shp] at (-2.6,-0.3) {$L\times L\times 2$};
			\node[lab] at (-2.5,2.25) {links $U$};
			\fblock{-1.3}{0.0}{0.12}{1.6}{0.35}{gray}
			\node[shp] at (-1.1,-0.3) {$L\times L\times 1$};
			\node[lab] at (-1.15,2.25) {plaquettes};
			\draw[->,thick] (-2.15,0.8) -- (-1.3,0.8);
			\fblock{0.6}{0.0}{0.2}{1.6}{0.35}{augblue}
			\node[shp] at (0.8,-0.3) {$L\times L\times 3$};
			\draw[->,thick] (-0.8,0.8) -- (0.6,0.8);
			\node[lab] at (-0.1,1.1) {augment};
			\fblock{3.2}{0.0}{0.55}{1.6}{0.35}{teal}
			\node[shp] at (3.6,-0.3) {$L\times L\times 16$};
			\draw[->,thick] (1.2,0.8) -- (3.2,0.8);
			\node[lab] at (2.2,1.25) {bilinear\\L-Conv};
			\node[lab] at (2.2,0.35) {kernel $2$};
			\node[merge] (m) at (4.75,0.8) {$+$};
			\draw[->,thick] (4.15,0.8) -- (m);
			\draw[->,orange!70!black] (dn.south) -- node[right, shp] {$16$} (m);
			\fblock{6.1}{0.0}{0.75}{1.6}{0.35}{augblue}
			\node[shp] at (6.6,-0.3) {$L\times L\times 33$};
			\draw[->,thick] (m) -- (6.1,0.8);
			\node[lab] at (5.45,1.1) {augment};
			\fblock{9.0}{0.0}{0.24}{1.6}{0.35}{teal}
			\node[shp] at (9.25,-0.3) {$L\times L\times 2$};
			\draw[->,thick] (7.25,0.8) -- (9.0,0.8);
			\node[lab] at (8.05,1.25) {bilinear\\L-Conv};
			\node[lab] at (8.05,0.35) {kernel $2$};
			\node[bar=green, anchor=west, minimum width=1.5cm] (kn) at (11.0,0.8) {drift $u^d_t$};
			\node[shp, below=1mm of kn] {$L\times L\times 2\times(N^2{-}1)$};
			\draw[->,thick] (9.65,0.8) -- (kn);
			\node[bar=gray, align=center] (sig) at (12.45,2.95) {$\sigma(t) = \sigma_0^{1-t}\sigma_1^{t}$\\$\sigma_0,\sigma_1$ trained};
			\node[font=\scriptsize\itshape, above=1mm of sig] {noise schedule};
			\node[font=\scriptsize\itshape, anchor=west] at (-3.2,-1.25) {flow layer};
			\fblock{-2.8}{-3.9}{0.24}{1.6}{0.35}{gray}
			\node[lab] at (-2.5,-1.7) {links $\tilde{U}$};
			\node[shp] at (-2.6,-4.2) {$L\times L\times 2$};
			\draw[->,thick] (-2.15,-3.1) -- (0.85,-3.1);
			\node[lab] at (-0.65,-2.8) {mask};
			\node[lab] at (-0.65,-3.4) {$4$ patterns, cycled};
			\begin{scope}[shift={(1.0,-3.7)}]
				\def\c{0.4}
				\fill[flowred!18] (0,0) rectangle (4*\c,3*\c);
				\foreach \i in {0,...,4} \draw[black!35, line width=0.4pt] (\i*\c,0) -- (\i*\c,3*\c);
				\foreach \j in {1,3} \draw[black!35, line width=0.4pt] (0,\j*\c) -- (4*\c,\j*\c);
				\draw[flowred, line width=1.4pt] (0,0) -- (4*\c,0) (0,2*\c) -- (4*\c,2*\c);
				\draw[black!75, line width=0.8pt] (\c,\c) rectangle (2*\c,3*\c);
				\foreach \i in {0,...,4} \foreach \j in {0,...,3} \fill[black!60] (\i*\c,\j*\c) circle (0.6pt);
			\end{scope}
			\node[shp, align=center] at (1.8,-4.1) {active links (red) and\\their two plaquettes};
			\node[bar=violet, anchor=west] (shift) at (6.6,-3.1) {shift eigenangles\\of $G$};
			\draw[->,thick] (2.75,-3.1) -- node[below, lab] {staples} (shift);
			\node[bar=violet, minimum width=32mm] (mlp) at (6.9,-1.75) {MLP (width $32\to8$)};
			\node[bar=orange, left=5mm of mlp] (emb) {Dense $64\to32$, ReLU};
			\node[bar=orange, left=5mm of emb] (ff2) {Fourier features};
			\node[draw, circle, inner sep=1.5pt, left=4mm of ff2] (t2) {$t$};
			\draw[->] (t2) -- (ff2);
			\draw[->] (ff2) -- node[above, shp] {$64$} (emb);
			\draw[->] (emb) -- node[above, shp] {$32$} (mlp);
			\draw[->] (5.9,-3.1) -- node[left, lab] {invariants of $V$} (5.9,-3.1 |- mlp.south);
			\draw[->,orange!70!black] (shift.north |- mlp.south) -- node[right, shp] {$a_m$, $8$} (shift.north);
			\fblock{11.4}{-3.9}{0.24}{1.6}{0.35}{flowred}
			\node[lab] at (11.6,-1.7) {updated links};
			\node[shp] at (11.65,-4.2) {$L\times L\times 2$};
			\draw[->,thick] (shift) -- node[above, lab] {update} node[below, lab] {active links} (11.4,-3.1);
		\end{tikzpicture}
		\caption{Networks of the FACT sampler. Top: the drift network $u_t^d$, a two-layer gauge-equivariant L-CNN. Plaquettes of the links $U$ enter as one channel. Before each bilinear lattice convolution (L-Conv), channels are augmented with their Hermitian conjugates and the identity ($1\to3$, $16\to33$). A Fourier-feature time embedding enters after the first layer ($+$), a second bilinear L-Conv maps the result to $2$ channels (one per link direction), and projection onto $\mathfrak{su}(N)$ [Eq.~\eqref{sm:eq:proj}] gives $u^d_t$. Top right: trainable noise schedule $\sigma(t)$. Bottom: the flow layer $\Phi_k$. A cycling mask selects active links (red), each lying in two plaquettes whose remaining links are frozen. The map $h_t$ shifts the eigenangles of $G = U_\mu(x)\,\hat V$ [Eqs.~\eqref{sm:eq:staplemap}--\eqref{sm:eq:flowmap}] using coefficients $a_m(t,V)$ predicted from $t$ and staple invariants of $V$, returning $\Phi_k(\tilde{U})$ and its exact log-Jacobian $\ell_k$.}
		\label{sm:fig:arch}
	\end{figure}
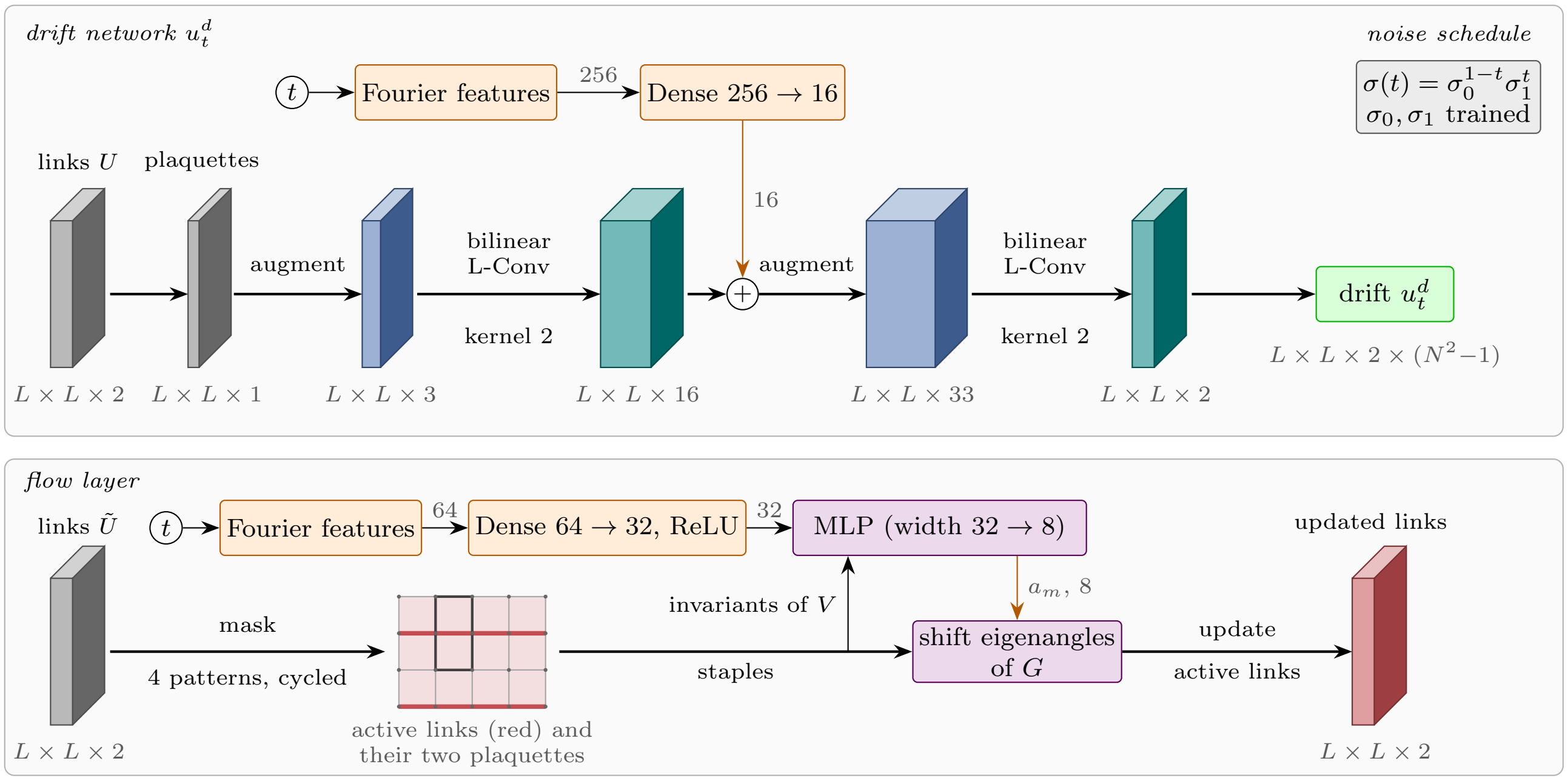

	In this section we describe the networks behind the drift velocity $u_t^d$ and the flow layer $\Phi_k$ of Sec.~\ref{sm:process}, and how they are trained and run. Both preserve $\mathrm{SU}(N)$ gauge equivariance. \Cref{sm:fig:arch} summarizes the networks and Algorithms~\ref{sm:alg:train} and~\ref{sm:alg:gen} summarize training and generation.
	
	\subsection{Network architecture}
	\label{sm:arch}
	
	The forward step of Eqs.~\eqref{sm:eq:forward}--\eqref{sm:eq:flowvel} contains three learned parts: the drift network $u_t^d$, the flow layer $\Phi_k$, and the endpoints $\sigma_0$ and $\sigma_1$ of the noise schedule of Eq.~\eqref{sm:eq:sigma}. The Langevin drift $K^S_t$ is fixed by the action.
	
	\textit{Drift network.}---The drift velocity $u_t^d\equiv u^d(U,t)$ is computed by a two-layer gauge-equivariant lattice convolutional neural network (L-CNN)~\cite{favoni2022lattice,aarts2026equivariant} with kernel size $2$ in both layers. The input is the field of $1\times 1$ plaquettes at every site, forming one gauge-covariant matrix channel. Before each bilinear convolution, the $C$ input channels $X_c$ are augmented to $2C+1$ channels,
	\begin{equation}
		\{X_c\}_{c=1}^{C} \to \bigl\{X_1,\dots,X_C,\;X_1^\dagger,\dots,X_C^\dagger,\;I\bigr\},
		\label{sm:eq:augment}
	\end{equation}
	by appending their Hermitian conjugates and the identity matrix $I$. Both are needed for a bilinear layer to represent opposite loop orientations, linear terms, and constant shifts~\cite{aarts2026equivariant}. Each layer parallel-transports neighboring channels along Wilson lines built from $U$ and combines them bilinearly with real weights. The first layer maps $3$ augmented channels to $16$ output channels, and the second maps $33$ augmented channels to one matrix channel $X^\mu_x$ per link direction $\mu$.
	
	Time $t$ enters the network after the first layer as a scalar $f(t)$, added to each of the $16$ channels via a random Fourier-feature embedding~\cite{tancik2020fourier},
	\begin{equation}
		f(t) = \mathrm{Dense}\bigl([\sin(2\pi\omega t), \cos(2\pi\omega t)]\bigr),
		\label{sm:eq:timeembed}
	\end{equation}
	with $\omega \in \mathbb{R}^{128}$ fixed at initialization. The second-layer output $X^\mu_x$ is projected onto $\mathfrak{su}(N)$ at every link,
	\begin{equation}
		\bigl[u_t^d(U)\bigr]^a_{x,\mu} = 2\,\mathrm{Im}\,\mathrm{tr}\bigl(\tau^a X^\mu_x\bigr),
		\label{sm:eq:proj}
	\end{equation}
	with the generators $\tau^a$ of Eq.~\eqref{sm:eq:forward}.
	
	\textit{Flow layer.}---The deterministic map $\Phi_k$ is a gauge-equivariant coupling layer~\cite{kanwar2020equivariance,boyda2021sampling}. A parity mask selects active links along parallel rows or columns while freezing every other link in the two plaquettes sharing each active link. Because the staples around every active link are frozen, the active links decouple, so the Jacobian of $\Phi_k$ is block-diagonal and its log-determinant sums directly over active links. The mask cycles through four patterns by alternating between rows/columns of active links indexed by even/odd positional index, updating every link once per four-step cycle.
	
	For each active link $U_\mu(x)$ at site $x$ in direction $\mu$, we form the sum $V$ of its two frozen staples and project it onto a unitary matrix $\hat V \in \mathrm{U}(N)$ via its unitary polar factor,
	\begin{equation}
		\hat V = V\,(V^\dagger V)^{-1/2}.
		\label{sm:eq:polar}
	\end{equation}
	Under a gauge transformation $\Omega$, the product $G = U_\mu(x)\,\hat V$ transforms solely at site $x$,
	\begin{equation}
		G \to \Omega(x)\,G\,\Omega(x)^\dagger,
		\label{sm:eq:Wgauge}
	\end{equation}
	so any conjugation-equivariant map $h_t$ acting on $G$ gives a gauge-equivariant update,
	\begin{equation}
		U_\mu(x) \to h_t(G)\,\hat V^\dagger, \qquad G = U_\mu(x)\,\hat V.
		\label{sm:eq:staplemap}
	\end{equation}
	Here $h_t$ shifts the eigenangles $\{\varphi_i\}_{i=1}^N$ of $G$ by a zero-mean displacement,
	\begin{equation}
		\varphi_i \to \varphi_i + \delta\varphi_i - \frac{1}{N}\sum_{j=1}^N \delta\varphi_j, \qquad
		\delta\varphi_i = \Delta t\sum_{m=1}^8 a_m(t,V)\sin(m\varphi_i).
		\label{sm:eq:flowmap}
	\end{equation}
	Subtracting the average shift leaves the sum of the eigenangles fixed,
	\begin{equation}
		\det h_t(G) = e^{\mathrm{i}\sum_i\varphi_i} = \det G,
		\label{sm:eq:detfix}
	\end{equation}
	so the updated link $h_t(G)\,\hat V^\dagger$ remains in $\mathrm{SU}(N)$. A ReLU multilayer perceptron (MLP) of hidden width $32$ and output $8$ predicts $a_m(t,V)$ from a Fourier time embedding of the form of Eq.~\eqref{sm:eq:timeembed} with fixed $\omega\in\mathbb{R}^{32}$ and gauge-invariant staple inputs.
	
	\textit{Reprojection.}---In single-precision arithmetic, matrix multiplication can move links slightly off $\mathrm{SU}(N)$. After the Langevin move at every step (Algorithm~\ref{sm:alg:train}), we restore them with one Newton--Schulz iteration~\cite{bjorck1971iterative,higham2008functions} and a determinant phase fix,
	\begin{equation}
		U \leftarrow \tfrac12 U(3 - U^\dagger U), \qquad U \leftarrow U\,e^{-\mathrm{i}\arg\det U/N}.
		\label{sm:eq:reproject}
	\end{equation}
	It corrects only round-off error and introduces no bias.
	
	\subsection{Training protocol}
	
	Minimizing the loss $\mathcal{L}$ of Eq.~\eqref{sm:eq:loss} minimizes the KL divergence between the forward and backward path distributions [Eq.~\eqref{sm:eq:klbound}; see also Eq.~(10) of the main text]. In practice it is the average over a batch of $N_s$ generated paths,
	\begin{equation}
		\mathcal{L} \approx \frac{1}{N_s}\sum_{n=1}^{N_s} W^{(n)}.
		\label{sm:eq:batchloss}
	\end{equation}
	This trains $u_t^d$, the flow-layer MLP, and $\sigma_0, \sigma_1$ together on generated trajectories without an equilibrium ensemble.
	
	Trajectories begin from Haar-random links ($t=0$) and run for $T_{\mathrm{train}}$ steps (Algorithm~\ref{sm:alg:train}). Both gauge groups use $N_{\mathrm{it}} = 4000$ Adam iterations~\cite{kingma2015adam}, cosine learning-rate decay from $2\times 10^{-3}$ to $10^{-4}$~\cite{loshchilov2017sgdr}, gradient norms clipped at $100$, and initial noise widths $\sigma_0 = 3.0$, $\sigma_1 = 1.2$. Backpropagation runs through checkpointed trajectory segments~\cite{chen2016training} in single precision with CUDA graphs. For SU(2) with $\beta_1 = 10$, we train with batch size $N_s = 48$ and $8$ segments ($2.4$~h at $T_{\mathrm{train}} = 1000$ on an RTX 4090), reaching trained endpoints $(\sigma_0,\sigma_1) = (4.29, 1.90)$. For SU(3) with $\beta_1 = 25$, we use $N_s = 32$ and $20$ segments ($15.5$~h at $T_{\mathrm{train}} = 1000$ on an RTX 4090), reaching $(\sigma_0,\sigma_1) = (3.68, 1.55)$.
	
	\begin{suppalgorithm}{Training}{sm:alg:train}
		\begin{algorithmic}[1]
			\Require steps $T_{\mathrm{train}}$; batch $N_s$; iterations $N_{\mathrm{it}}$
			\For{$j = 1, \dots, N_{\mathrm{it}}$}
			\State draw Haar-random links $U_0^{(n)}$, $n = 1,\dots,N_s$; set $W_{\mathrm{step}}^{(n)} \gets 0$
			\For{$k = 0, \dots, T_{\mathrm{train}}-1$} \Comment{$t_k = k\Delta t$, $\Delta t = 1/T_{\mathrm{train}}$}
			\State $\mu^F_k \gets K^F_{t_k}(U_k)\Delta t$,\ \ $\alpha_k \gets \mu^F_k + \sigma(t_k)\sqrt{\Delta t}\,\xi_k$ \Comment{$K^F_t = K^S_t + u_t^d$, $\xi_k\sim\mathcal{N}(0,I)$}
			\State $\tilde{U}_k \gets e^{\mathrm{i}\alpha_k^a\tau^a}U_k$ \Comment{Langevin move}
			\State project $\tilde{U}_k$ onto $\mathrm{SU}(N)$ \Comment{Newton--Schulz step, Eq.~\eqref{sm:eq:reproject}}
			\State $U_{k+1} \gets \Phi_k(\tilde{U}_k)$,\ \ log-Jacobian $\ell_k$ \Comment{flow layer}
			\State $\mu^B_k \gets K^B_{t_{k+1}}(U_{k+1})\Delta t$ \Comment{$K^B_t = K^S_t - u_t^d$}
			\State $W_{\mathrm{step}} \gets W_{\mathrm{step}} + \bigl(\|\alpha_k+\mu^B_k\|^2 - \|\alpha_k-\mu^F_k\|^2\bigr)/\bigl(2\sigma^2(t_k)\Delta t\bigr) - \ell_k$
			\EndFor
			\State $W \gets W_{\mathrm{step}} + S_1(U_{T_{\mathrm{train}}})$ \Comment{Eq.~(9) of the main text at $t = 1$}
			\State $\mathcal{L} \gets N_s^{-1}\sum_n W^{(n)}$; back-propagate through the path (checkpointed); Adam step
			\EndFor
		\end{algorithmic}
	\end{suppalgorithm}
	
	\subsection{Path generation}
	
	As time $t \in [0,1]$ enters continuously and all layers are local and translationally covariant, a trained network runs at any step count $T_{\mathrm{gen}}$ and any lattice size $L$. During generation log-weights are recorded at every step and observables only at the required stops $\{t^{\mathrm{s}}\}$ (Algorithm~\ref{sm:alg:gen}). Rollouts run in single precision, while stored log-weights $W_t$ and observables are cast to double precision before reweighting. From a pool of $M$ paths with normalized weights $p_m$, observables are estimated as
	\begin{equation}
		\langle\mathcal{O}\rangle_{\pi_t} \approx \sum_{m=1}^{M} p_m\,\mathcal{O}(U^{(m)}_K), \qquad
		p_m = \frac{e^{-W_{t,m}}}{\sum_{j=1}^M e^{-W_{t,j}}}.
		\label{sm:eq:estimator}
	\end{equation}
	
	\begin{suppalgorithm}{Generation}{sm:alg:gen}
		\begin{algorithmic}[1]
			\Require trained networks; steps $T_{\mathrm{gen}}$; pool size $M$; stops $\{t^{\mathrm{s}}\}$
			\State draw Haar-random links $U_0^{(m)}$, $m = 1,\dots,M$; set $W_{\mathrm{step}}^{(m)} \gets 0$
			\For{$k = 0, \dots, T_{\mathrm{gen}}-1$} \Comment{no gradients}
			\State Langevin move, flow layer, and $W_{\mathrm{step}}$ update as in Algorithm~\ref{sm:alg:train}
			\State store $W_t \gets W_{\mathrm{step}} + S_t(U_{k+1})$ at $t = t_{k+1}$
			\If{$t_{k+1}$ is a stop}
			\State store the observables at $t = t_{k+1}$
			\EndIf
			\EndFor
			\State \Return the pool (estimates at each stop are averages weighted by $e^{-W_t}$, with no resampling)
		\end{algorithmic}
	\end{suppalgorithm}
	
	\FloatBarrier
	\section{Free-energy derivatives along differentiable paths}
	\label{sm:validation}
	
	In this section, we detail how one trained network produces the free energy per plaquette and its coupling derivatives,
	\begin{equation}
		f_t = -\frac{\log Z_t}{N_p}, \qquad
		f_t^{(n)} = \frac{d^n f_t}{d\beta_t^n},
		\label{sm:eq:fdef}
	\end{equation}
	up to $n = 3$ along the $\beta_t$-path, comparing three estimators against the exact two-dimensional character-expansion solution~\cite{migdal1975recursion,drouffe1983strong,rusakov1990loop}.
	
	\textit{Cumulant estimator.}---The action is linear in the coupling, $S_t(U) = \beta_t s(U)$ with coupling-independent $s$, so $\log Z_t$ is a cumulant generating function,
	\begin{equation}
		\log Z_t = \log\int dU\,e^{-\beta_t s(U)}, \qquad
		\partial_{\beta_t}^n\log Z_t = (-1)^n\,\kappa_n(s),
		\label{sm:eq:cgf}
	\end{equation}
	where $\kappa_n(s)$ is the $n$-th cumulant of $s$. With the normalized path weights $p_m$ and $p_m$-weighted expectation $\langle\cdot\rangle$ of Eq.~\eqref{sm:eq:estimator}, the first three cumulants are
	\begin{equation}
		\kappa_1(s) = \bar s = \sum_{m=1}^M p_m s_m, \qquad
		\kappa_n(s) = \langle(s - \bar s)^n\rangle = \sum_{m=1}^M p_m (s_m - \bar s)^n \qquad (n = 2, 3),
		\label{sm:eq:cumulant}
	\end{equation}
	giving
	\begin{equation}
		f_t^{(1)} = \frac{\bar s}{N_p}, \qquad
		f_t^{(2)} = -\frac{\kappa_2(s)}{N_p}, \qquad
		f_t^{(3)} = \frac{\kappa_3(s)}{N_p}.
		\label{sm:eq:fcum}
	\end{equation}
	This estimator needs only $s$ and the path weights at each stop, though higher moments of an extensive observable become noisy at finite $M$.
	
	\begin{figure}[t]
		\centering
		\includegraphics[width=\linewidth]{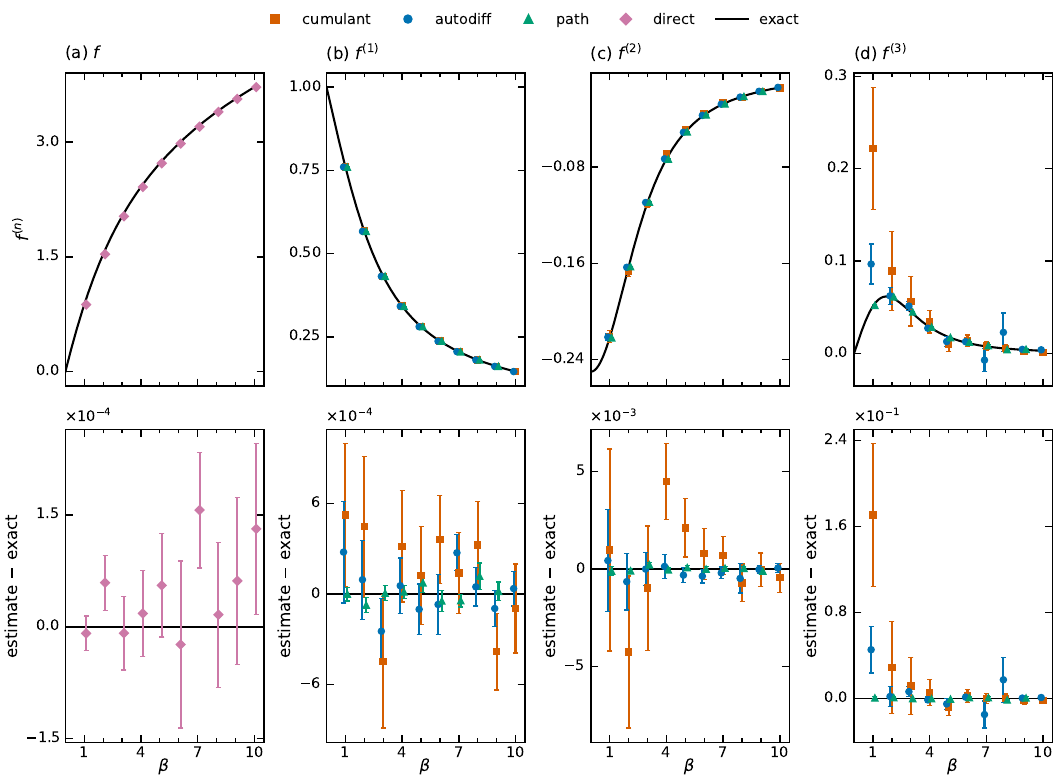}
		\caption{Free energy and its first three derivatives along the path for the learned flow in SU(2) with $\beta_1 = 10$, $L = 16$, and $M = 4096$ independent paths per coupling (networks trained at $L = 8$): (a) $f$, (b) $f^{(1)}$, (c) $f^{(2)}$, and (d) $f^{(3)}$ against $\beta$. Top row: estimates (cumulant, autodiff, path route) and the exact curve (line). Bottom row: estimate minus exact, points slightly shifted in $\beta$ for clarity. In (a), points show the direct estimate $-\log\hat Z_t/N_p$ from the path weights; the path route is omitted at $\beta_1$, where its fit window is one-sided. Error bars: bootstrap standard errors, $1000$ resamples over paths.}
		\label{sm:fig:derivs}
	\end{figure}
	
	\begin{figure}[tbp]
		\centering
		\includegraphics[width=\linewidth]{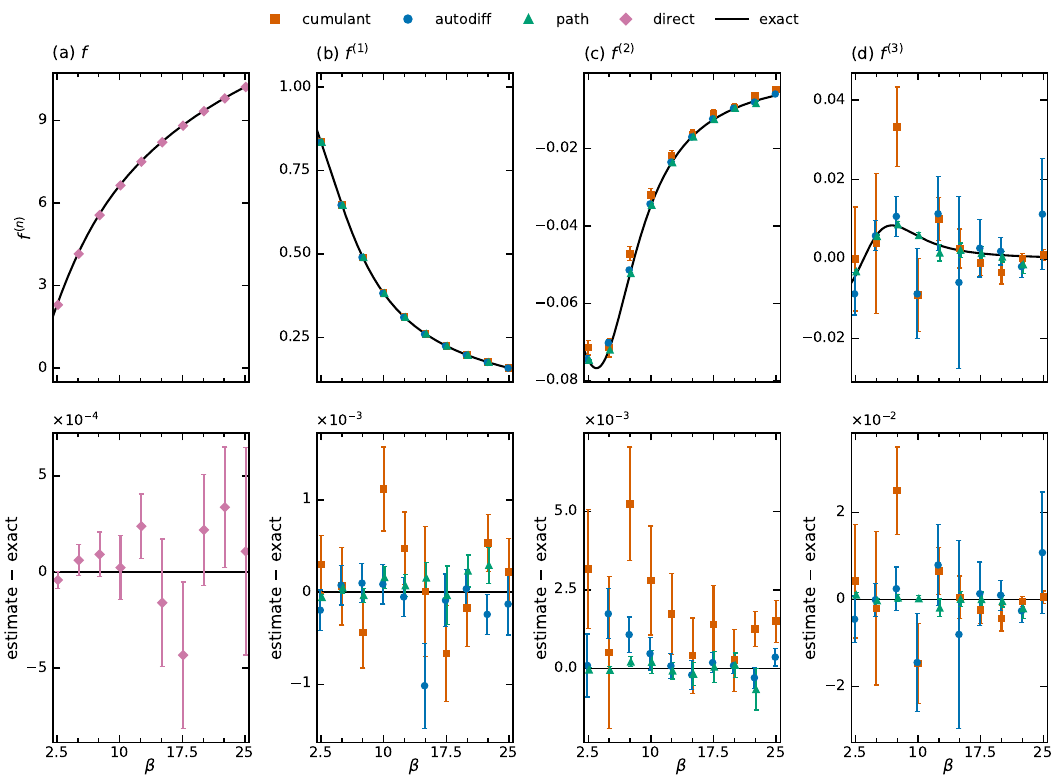}
		\caption{Same as \Cref{sm:fig:derivs} for SU(3) with $\beta_1 = 25$.}
		\label{sm:fig:derivs_su3}
	\end{figure}
	
	\textit{Automatic differentiation.}---Nested forward-mode automatic differentiation of $W_t$ with respect to $\beta_t = t\beta_1$ at fixed noise $\xi_k$ gives
	\begin{equation}
		W_t^{(n)} = \partial_{\beta_t}^n W_t\Big|_{\{\xi_k\}}, \qquad n \le 3,
		\label{sm:eq:Wn}
	\end{equation}
	with no finite-difference error. By Eq.~\eqref{sm:eq:reweight}, $f_t = -N_p^{-1}\log\mathbb{E}_F[e^{-W_t}]$, and differentiating it gives
	\begin{equation}
		\begin{aligned}
			f_t^{(1)} &= \frac{\langle W_t^{(1)}\rangle}{N_p}, \qquad
			f_t^{(2)} = \frac{\langle W_t^{(2)}\rangle - \mathrm{Var}(W_t^{(1)})}{N_p},\\
			f_t^{(3)} &= \frac{\langle W_t^{(3)}\rangle - 3\,\mathrm{Cov}(W_t^{(1)},W_t^{(2)}) + \left\langle\left(W_t^{(1)}-\langle W_t^{(1)}\rangle\right)^3\right\rangle}{N_p},
		\end{aligned}
		\label{sm:eq:fdn}
	\end{equation}
	where $\langle\cdot\rangle$, $\mathrm{Var}$, and $\mathrm{Cov}$ are evaluated under the same path weights $p_m$. Because autodiff uses pathwise derivatives of $W_t$, it avoids higher moments of the extensive action.
	
	\textit{Path route.}---Since one evolution provides $\hat f_t$ at every intermediate step $\beta_t$, derivatives can be extracted directly from the free-energy curve. Around each target $\beta_t$, we fit a local polynomial of degree $d = n + 2$ in a window of half-width $h$,
	\begin{equation}
		\hat f_{t'} \approx \sum_{j=0}^{d} b_j\,(\beta_{t'} - \beta_t)^j, \qquad |\beta_{t'} - \beta_t| \le h,
		\label{sm:eq:localpoly}
	\end{equation}
	and differentiate the fit, which gives the estimate of $f_t^{(n)}$ as $D_d(h) = n!\,b_n$. Larger $h$ reduces statistical noise by pooling adjacent couplings at the cost of increasing polynomial truncation bias. Following Ref.~\cite{calonico2018effect}, we estimate the bias of $D_{n+2}(h)$ from its difference against a degree-$(n+4)$ fit,
	\begin{equation}
		\delta(h) = D_{n+2}(h) - D_{n+4}(h),
		\label{sm:eq:pathbias}
	\end{equation}
	and choose $h$ to minimize the estimated mean squared error
	\begin{equation}
		\widehat{\mathrm{MSE}}(h) = \max\bigl(0,\, \delta(h)^2 - \mathrm{Var}[\delta(h)]\bigr) + \mathrm{Var}\bigl[D_{n+2}(h)\bigr],
		\label{sm:eq:pathmse}
	\end{equation}
	where variances are computed by bootstrap over paths.
	
	\textit{Comparison.}---In \Cref{sm:fig:derivs,sm:fig:derivs_su3} we compare the three estimators against the exact curves for the learned flow (LF) trained at $L = 8$ and applied at $L = 16$ in SU(2) with $\beta_1 = 10$ and SU(3) with $\beta_1 = 25$, respectively. In both groups, trajectories run for $T = 1000$ steps with every step saved, and each of the ten couplings shown uses an independent pool of $M = 4096$ paths. Overall, both groups show a clear progression of increasing precision from the cumulant estimator to autodiff and finally to the path route. At the endpoint $\beta_1$, the window is one-sided, and boundary extrapolation inflates the path-route error, so that point is omitted. For both, the path route achieves the best estimates with the smallest errors.
	
	In SU(2) [\Cref{sm:fig:derivs}], the cumulant estimator has the largest uncertainties and departs from the exact curve in $f^{(2)}$ and especially in $f^{(3)}$ at weak coupling. Autodiff substantially reduces the error bars across all three derivative orders and tracks the exact curves much more closely, while the path route improves further, yielding the smallest errors and closest agreement throughout, with its advantage over autodiff growing with derivative order $n$. In SU(3) [\Cref{sm:fig:derivs_su3}], the same hierarchy holds for $n = 1$ and $n = 2$. The cumulant estimator is noisiest and lies systematically above the exact curve in $f^{(2)}$, autodiff reduces both the scatter and the bias, and the path route is the most precise. For $n = 3$, the cumulant estimator again shows pronounced deviations at weak coupling, whereas autodiff is sharper at weak coupling but develops a heavy tail in $W_t^{(3)}$ at stronger couplings as the effective sample size drops, so its error bar varies widely across pools and can exceed the cumulant error bar. The path route avoids this degradation and remains the most precise and consistent with the exact curve across the full range.

	\FloatBarrier
	\section{Fits and tests of the variance scaling law}
	\label{sm:fits}
	
	We now test the variance scaling law [Eq.~\eqref{sm:eq:law} and Eq.~(13) of the main text] across three sampler designs and under an alternative backward drift evaluation point; volume scaling is tested in Sec.~\ref{sm:volume}.
	
	\subsection{Isolating drift and flow: AF, IF, and LF}
	\label{sm:terms}
	
	To separate how $u^d$ and $\Phi_k$ contribute to $\mathrm{Var}\,W$, we compare three samplers with fixed network sizes, training objective, and step counts $T_{\mathrm{train}}$ (Table~\ref{sm:tab:samplers}). The FACT sampler of Sec.~\ref{sm:arch} is the learned flow (LF), in which both $u^d$ and $\Phi_k$ are trained. 
	In annealed flow (AF), the drift network is removed, while in the identity flow (IF) the flow layer is removed, such that
	\begin{equation}
		\begin{aligned}
			\text{AF:}&\qquad u^d = 0 &&\Longrightarrow\qquad K^F_t = K^B_t = K^S_t, \quad \mathcal{N}_t \equiv 0,\\
			\text{IF:}&\qquad \Phi_k = \mathrm{id} &&\Longrightarrow\qquad u^f = 0, \quad \ell_k = 0.
		\end{aligned}
		\label{sm:eq:samplers}
	\end{equation}
	Since AF retains only the annealed Langevin move, the flow $\Phi_k$, and $\sigma(t)$, and has no Hutchinson noise, it tests how well $\Phi_k$ transports probability on its own. On the other hand, IF measures how much noise LF removes by shifting transport into $\Phi_k$ while preserving $v_\infty$.
	
	\begin{table}[htbp]
		\caption{Drifts and flow layers of the three samplers.}
		\label{sm:tab:samplers}
		\begin{ruledtabular}
			\begin{tabular}{lcccc}
				Sampler & $K^F_t$ & $K^B_t$ & $u^{d}$ & Flow layer \\
				\hline
				Annealed flow (AF) & $K^S_t$ & $K^S_t$ & $0$ & yes \\
				Identity flow (IF) & $K^S_t + u_t^d$ & $K^S_t - u_t^d$ & $u_t^d$ & no \\
				Learned flow (LF) & $K^S_t + u_t^d$ & $K^S_t - u_t^d$ & $u_t^d$ & yes \\
			\end{tabular}
		\end{ruledtabular}
	\end{table}
	
	\begin{figure}[tbp]
		\includegraphics[width=\linewidth]{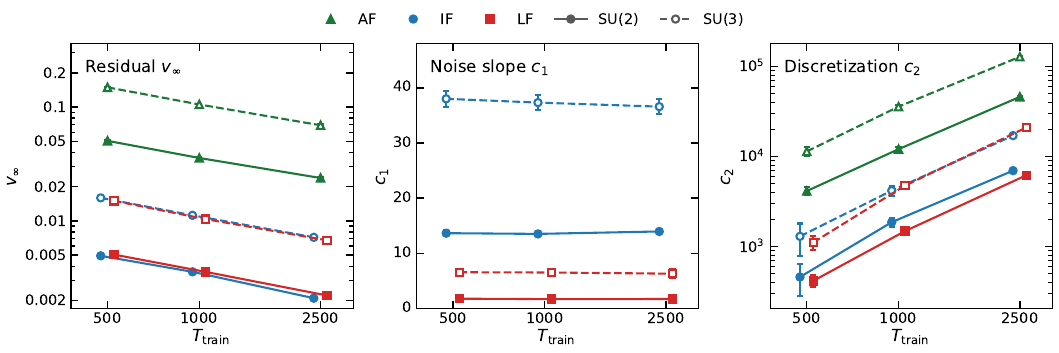}
		\caption{Three-term fits $v(T) = v_\infty + c_1/T + c_2/T^2$ of the weight variance per plaquette at $L = 8$ for SU(2) ($\beta_1 = 10$, filled markers, solid lines) and SU(3) ($\beta_1 = 25$, open markers, dashed lines), fitted over $T_{\mathrm{gen}} = 256$--$20\,000$ ($\ge 4096$ paths per point). Panels show the residual $v_\infty$ (left), the noise slope $c_1$ (middle), and the discretization term $c_2$ (right) versus $T_{\mathrm{train}} \in \{500, 1000, 2500\}$ for LF (red squares), IF (blue circles), and AF (green triangles; left and right panels only, since AF has $u^d = 0$ and $c_1 = 0$). Points are slightly shifted in $T_{\mathrm{train}}$ for clarity. Error bars: bootstrap standard errors.
		}
		\label{sm:fig:terms_ttrain}
	\end{figure}
	
	\Cref{sm:fig:terms_ttrain} shows the fitted coefficients of Eq.~\eqref{sm:eq:law} in SU(2) across $T_{\mathrm{train}} \in \{500, 1000, 2500\}$. Training at larger $T_{\mathrm{train}}$ lowers the residual $v_\infty$ for all three samplers (\Cref{sm:fig:terms_ttrain}, left). At every $T_{\mathrm{train}}$, IF and LF reach virtually identical $v_\infty$, so the total velocity $u_t = u^d_t + u^f_t$ achieves the same continuity accuracy with or without $\Phi_k$. Dropping $u^d$ in AF raises $v_\infty$ tenfold. AF samples at a larger learned $\sigma(t)$ than LF, which should shorten the autocorrelation time (Green--Kubo scaling, Sec.~\ref{sm:vinf}) and ideally lower $v_\infty$; instead, the larger $v_\infty$ obtained for AF reflects the limited expressivity of $\Phi_k$ alone and shows the need for the drift network.
	
	The noise slope $c_1$ behaves differently (\Cref{sm:fig:terms_ttrain}, middle). For both IF and LF, $c_1$ stays flat across $T_{\mathrm{train}}$, while shifting transport into $\Phi_k$, by using LF instead of IF, cuts $c_1$ by $87$--$88\%$ at every $T_{\mathrm{train}}$ because $\Phi_k$'s divergence enters deterministically through $-\ell_k$. For AF with $u^d = 0$, a three-term fit at $T_{\mathrm{train}} = 1000$ gives $c_1 = -2.0(15)$, consistent with $c_1 = 0$ within error. Meanwhile, $c_2$ grows rapidly with $T_{\mathrm{train}}$ across all three samplers (\Cref{sm:fig:terms_ttrain}, right). This is because networks trained at finer discretization amplify the finite-step discretization errors when evaluated at coarse $T_{\mathrm{gen}}$.
	
	To verify the fits are stable against the fit window and truncation order, we compare four different fits to Eq.~\eqref{sm:eq:law} over $T_{\mathrm{gen}} \in \{256, 500, 1000, 2500, 5000, 10\,000, 20\,000\}$: a two-term fit on $T_{\mathrm{gen}} \ge 2500$, three-term fits on all $T_{\mathrm{gen}}$ and on $T_{\mathrm{gen}} \ge 500$, and a four-term fit (adding $c_3/T_{\mathrm{gen}}^3$) on all $T_{\mathrm{gen}}$. Each fitted coefficient stays within its statistical error across all four forms.
	
\begin{figure}[tbp]
		\centering
		\includegraphics[width=\linewidth]{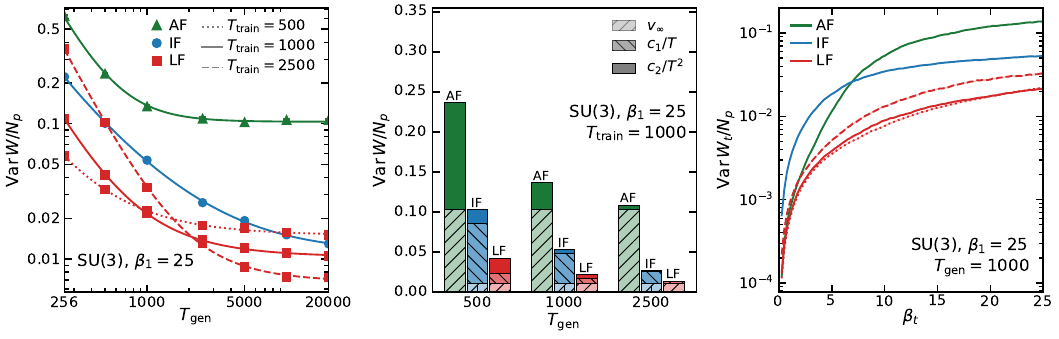}
		\caption{SU(3), $\beta_1 = 25$, $L = 8$, the counterpart of Fig.~4 of the main text. Left: $\mathrm{Var}\,W/N_p$ against $T_{\mathrm{gen}}$ with three-term fits of Eq.~\eqref{sm:eq:law} for LF (red squares) trained at $T_{\mathrm{train}} = 500$, $1000$, and $2500$, IF (blue circles), and AF (green triangles, $c_1 = 0$ fit) at $T_{\mathrm{train}} = 1000$. Center: breakdown of $\mathrm{Var}\,W/N_p$ into the three terms of $v = v_\infty + c_1/T + c_2/T^2$, fitted over $T_{\mathrm{gen}} = 256$--$20\,000$ steps for AF, IF, and LF trained at $T_{\mathrm{train}} = 1000$. Right: $\mathrm{Var}\,W_t/N_p$ along one $T_{\mathrm{gen}} = 1000$ path against $\beta_t$ for the same five networks, with colors and line styles as in the left panel. Error bars: bootstrap standard errors over paths.}
		\label{sm:fig:su3budget}
	\end{figure}

	The open markers in \Cref{sm:fig:terms_ttrain} indicate the comparison for SU(3), and in \Cref{sm:fig:su3budget} we show the SU(3) counterpart of Fig.~4 of the main text. In Table~\ref{sm:tab:allfits} we compile the fitted coefficients ($v_\infty$, $c_1$, $c_2$) and $\chi^2/\mathrm{dof}$ for the standard $2\times 2$-kernel networks at $L_{\mathrm{train}} = 8$ in SU(2) and SU(3), together with the SU(2) capacity ($3\times 3$ vs.\ standard $2\times 2$ kernel) and volume ($L_{\mathrm{train}} = 32$ vs.\ $L_{\mathrm{train}} = 8$) levers of Fig.~8 of the main text. The same separation of variance sources holds in SU(3), where shifting transport into $\Phi_k$ lowers $c_1$ by $83\%$ at every $T_{\mathrm{train}}$ while changing $v_\infty$ only marginally, whereas dropping $u^d$ in AF raises $v_\infty$ by a factor of $9.5$ over IF. The AF slope $c_1$ is zero within about two standard errors at each $T_{\mathrm{train}}$. As in SU(2), $v_\infty$ falls and $c_2$ grows with $T_{\mathrm{train}}$, while $c_1$ stays flat. Table~\ref{sm:tab:allfits} also documents the dependence on the SU(2) $3\times 3$-kernel and $L_{\mathrm{train}} = 32$ runs, which reduce $v_\infty$ while leaving $c_1$ unchanged within standard error.
	
	\begin{table}[tbp]
		\caption{Three-term fits $v(T_{\mathrm{gen}}) = v_\infty + c_1/T_{\mathrm{gen}} + c_2/T_{\mathrm{gen}}^2$ at $t = 1$ across SU(2) ($\beta_1 = 10$), SU(2) capacity and transfer levers, and SU(3) ($\beta_1 = 25$). Weighted least squares over $T_{\mathrm{gen}} = 256$--$20\,000$ ($256$--$10\,000$ at $L = 32$), $\ge 4096$ paths per point.}
		\label{sm:tab:allfits}
		\begin{ruledtabular}
			\begin{tabular}{lllcccc}
				Group & Sampler / setting & $T_{\mathrm{train}}$ & $v_\infty$ & $c_1$ & $c_2$ & $\chi^2/\mathrm{dof}$ \\
				\hline
				SU(2), $L = 8$ & IF & $500$ & $0.00493(10)$ & $13.6(5)$ & $4.6(18)\times 10^{2}$ & $3.4/4$ \\
				$2\times 2$ kernel& IF & $1000$ & $0.00357(9)$ & $13.5(5)$ & $1.87(20)\times 10^{3}$ & $6.0/4$ \\
				& IF & $2500$ & $0.00209(7)$ & $14.0(5)$ & $6.99(29)\times 10^{3}$ & $1.6/4$ \\
				& LF & $500$ & $0.00506(8)$ & $1.77(21)$ & $4.17(64)\times 10^{2}$ & $1.0/4$ \\
				& LF & $1000$ & $0.00356(6)$ & $1.69(21)$ & $1.49(8)\times 10^{3}$ & $2.6/4$ \\
				& LF & $2500$ & $0.00221(5)$ & $1.71(27)$ & $6.21(16)\times 10^{3}$ & $2.1/4$ \\
				& AF & $1000$ & $0.0357(5)$ & $-2.0(15)$ & $1.21(6)\times 10^{4}$ & $5.1/4$ \\
				& AF ($c_1 = 0$) & $1000$ & $0.0352(4)$ & $0$ (fixed) & $1.142(26)\times 10^{4}$ & $6.9/5$ \\
				\hline
				SU(2) levers & IF, $3\times 3$ kernel ($L = 8$) & $1000$ & $0.00184(6)$ & $13.6(4)$ & $1.35(17)\times 10^{3}$ & $4.6/4$ \\
				& LF, $3\times 3$ kernel ($L = 8$) & $1000$ & $0.00179(3)$ & $1.73(13)$ & $1.10(6)\times 10^{3}$ & $3.2/4$ \\
				& IF, $L_{\mathrm{train}} = 32$ ($L = 32$) & $1000$ & $0.00294(7)$ & $14.0(4)$ & $8.2(17)\times 10^{2}$ & $11.4/4$ \\
				& LF, $L_{\mathrm{train}} = 32$ ($L = 32$) & $1000$ & $0.00310(5)$ & $1.55(18)$ & $1.20(7)\times 10^{3}$ & $16.4/4$ \\
				\hline
				SU(3), $L = 8$ & IF & $500$ & $0.01593(33)$ & $38.0(14)$ & $1.30(51)\times 10^{3}$ & $2.7/4$ \\
				$2\times 2$ kernel& IF & $1000$ & $0.01119(26)$ & $37.3(13)$ & $4.20(54)\times 10^{3}$ & $4.2/4$ \\
				& IF & $2500$ & $0.00717(20)$ & $36.6(13)$ & $1.71(7)\times 10^{4}$ & $0.7/4$ \\
				& LF & $500$ & $0.01500(23)$ & $6.57(62)$ & $1.11(20)\times 10^{3}$ & $3.1/4$ \\
				& LF & $1000$ & $0.01035(17)$ & $6.52(57)$ & $4.76(21)\times 10^{3}$ & $2.8/4$ \\
				& LF & $2500$ & $0.00675(14)$ & $6.30(85)$ & $2.11(6)\times 10^{4}$ & $7.1/4$ \\
				& AF & $500$ & $0.1491(21)$ & $2.4(45)$ & $1.14(13)\times 10^{4}$ & $0.4/4$ \\
				& AF & $1000$ & $0.1054(16)$ & $-8.0(44)$ & $3.59(16)\times 10^{4}$ & $2.5/4$ \\
				& AF & $2500$ & $0.0692(12)$ & $-12.6(59)$ & $1.286(34)\times 10^{5}$ & $10.1/4$ \\
				& AF ($c_1 = 0$) & $500$ & $0.1499(15)$ & $0$ (fixed) & $1.205(43)\times 10^{4}$ & $0.7/5$ \\
				& AF ($c_1 = 0$) & $1000$ & $0.1034(11)$ & $0$ (fixed) & $3.33(7)\times 10^{4}$ & $5.8/5$ \\
				& AF ($c_1 = 0$) & $2500$ & $0.0672(8)$ & $0$ (fixed) & $1.226(19)\times 10^{5}$ & $14.7/5$ \\
			\end{tabular}
		\end{ruledtabular}
	\end{table}
	
	\subsection{Backward drift evaluation point}
	\label{sm:bpoint}
	
	In Eq.~\eqref{sm:eq:bdrift}, the backward mean $\mu^B_k$ is evaluated at the post-flow configuration $U_{k+1}$. One can instead evaluate it at the pre-flow configuration $\tilde{U}_k$,
	\begin{equation}
		\mu^{B,\mathrm{post}}_k = K^B_{t_{k+1}}(U_{k+1})\,\Delta t, \qquad
		\mu^{B,\mathrm{pre}}_k = K^B_{t_{k+1}}(\tilde{U}_k)\,\Delta t,
		\label{sm:eq:bpoints}
	\end{equation}
	making the backward Langevin step mirror the forward one. Because a single flow step shifts links by $O(\Delta t)$ (Sec.~\ref{sm:bridge}), the two points differ by $O(\Delta t)$ in step drift and $O(\Delta t)$ in path log-weight. For IF, $\tilde{U}_k = U_{k+1}$, so both choices coincide, and we compare only AF and LF.
	
\begin{figure}[tbp]
		\centering
		\includegraphics[width=0.6\linewidth]{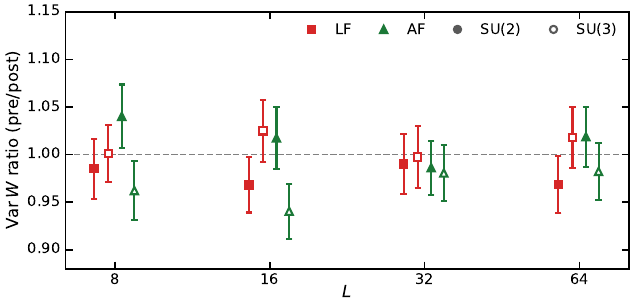}
		\caption{Ratio of $\mathrm{Var}\,W$ at $t = 1$ with the backward drift evaluated at the pre-flow point to that at the post-flow point (pre/post), against lattice size $L$, for LF (red squares) and AF (green triangles) at $T_{\mathrm{gen}} = 1000$, for SU(2) ($\beta_1 = 10$, filled markers) and SU(3) ($\beta_1 = 25$, open markers). Points are slightly shifted in $L$ for clarity. Networks are trained at $L = 8$, and each variance uses $4096$ paths. Error bars: bootstrap standard errors over paths, with the two variances treated as independent.}
		\label{sm:fig:bpoint}
	\end{figure}

	Both choices share the same loss minimum $\mathbb{E}_F[W] = -\log Z$ and yield the same continuity equation as $\Delta t \to 0$. Training LF and AF ($T_{\mathrm{train}} = 1000$) at the pre-flow point gives $L = 8$ fits of Eq.~\eqref{sm:eq:law} that agree with those of the post-flow networks within standard errors for both SU(2) and SU(3) (Table~\ref{sm:tab:bpoint}). \Cref{sm:fig:bpoint} shows the pre-flow to post-flow $\mathrm{Var}\,W$ ratio across $L = 8$--$64$ at $T_{\mathrm{gen}} = 1000$, which stays within a few percent for both SU(2) and SU(3). Evaluating $u_t^d$ once at $U_{k+1}$ provides both $K^B_{t_{k+1}}(U_{k+1})$ of step $k$ and $K^F_{t_{k+1}}(U_{k+1})$ of step $k+1$, halving drift evaluations relative to the pre-flow point. We therefore use the post-flow point throughout.

	\begin{table}[tbp]
		\caption{Three-term fits of $v(T_{\mathrm{gen}})$ at $t = 1$ with the backward drift evaluated at the post-flow point and at the pre-flow point for SU(2) ($\beta_1 = 10$) and SU(3) ($\beta_1 = 25$), $L = 8$, $T_{\mathrm{train}} = 1000$. Weighted least squares over $T_{\mathrm{gen}} = 256$--$20\,000$, $4096$ paths per point.}
		\label{sm:tab:bpoint}
		\begin{ruledtabular}
			\begin{tabular}{lllccc}
				Group & Sampler & Backward point & $v_\infty$ & $c_1$ & $c_2$ \\
				\hline
				SU(2) & LF & post-flow & $0.00356(6)$ & $1.69(21)$ & $1.49(8)\times10^{3}$ \\
				& LF & pre-flow & $0.00349(6)$ & $1.61(21)$ & $1.54(8)\times10^{3}$ \\
				& AF & post-flow & $0.0357(5)$ & $-2.0(15)$ & $1.21(6)\times10^{4}$ \\
				& AF & pre-flow & $0.0362(5)$ & $-1.4(15)$ & $1.16(6)\times10^{4}$ \\
				\hline
				SU(3) & LF & post-flow & $0.01035(17)$ & $6.52(57)$ & $4.76(21)\times10^{3}$ \\
				& LF & pre-flow & $0.01077(18)$ & $6.49(65)$ & $4.47(25)\times10^{3}$ \\
				& AF & post-flow & $0.1054(16)$ & $-8.0(44)$ & $3.59(16)\times10^{4}$ \\
				& AF & pre-flow & $0.1043(16)$ & $-10.4(44)$ & $3.58(16)\times10^{4}$ \\
			\end{tabular}
		\end{ruledtabular}
	\end{table}
	
	\section{Volume intensivity and statistical efficiency}
	\label{sm:efficiency}
	
	In this section we prove and test the volume intensivity of the log-weight variance per plaquette across $L = 8$--$64$ and derive the resulting log-normal scaling of the effective sample size and its finite-pool saturation.
	
	\subsection{Intensivity of the log-weight variance}
	\label{sm:intensive}
	
	Given the finite receptive field of the networks (Sec.~\ref{sm:arch}), we can write $W_t$ in Eq.~\eqref{sm:eq:logratio} as a sum over plaquette contributions,
	\begin{equation}
		W_t = \sum_p \psi_p,
		\label{sm:eq:wsplit}
	\end{equation}
	where $\psi_p$ depends only on a local neighborhood of $p$. On a periodic $L\times L$ lattice, translational invariance gives every $\psi_p$ the same marginal distribution. Fixing a reference plaquette $p_0$ yields
	\begin{equation}
		\mathrm{Var}\,W_t = \mathrm{Var}\Bigl(\sum_p \psi_p\Bigr) = \sum_{p,p'}\mathrm{Cov}(\psi_p,\psi_{p'}) = N_p\sum_{p'}\mathrm{Cov}(\psi_{p_0},\psi_{p'}).
		\label{sm:eq:intensive}
	\end{equation}
	Because $\mathrm{Cov}(\psi_{p_0},\psi_{p'})$ decays with separation between $p_0$ and $p'$, the sum over $p'$ converges to an $L$-independent limit as $L$ grows. Thus $\mathrm{Var}\,W_t \propto N_p$, making $v(T,t)$ and the coefficients $v_\infty(t)$, $c_1(t)$, and $c_2(t)$ in Eq.~\eqref{sm:eq:law} intensive.
	
	\subsection{Volume scaling test}
	\label{sm:volume}
	
\begin{figure}[tbp]
		\includegraphics[width=\linewidth]{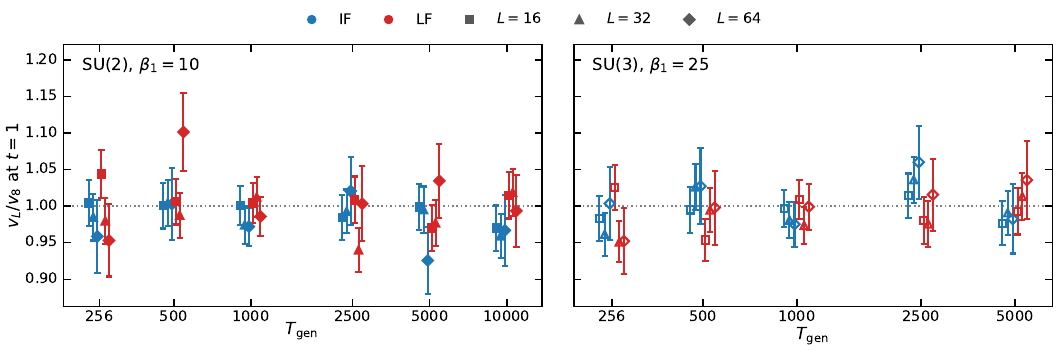}
		\caption{Measured weight variance per plaquette at lattice extent $L$ relative to $L = 8$, $v_L/v_8$, at $t = 1$ against $T_{\mathrm{gen}}$, for SU(2) ($\beta_1 = 10$, left, filled markers) and SU(3) ($\beta_1 = 25$, right, open markers). Networks trained at $L = 8$ are evaluated without retraining for IF (blue) and LF (red) at $L = 16, 32, 64$ (horizontally offset for legibility). Each point uses $4096$ paths. Dotted line: $v_L/v_8 = 1$. Error bars: bootstrap standard errors over paths.}
		\label{sm:fig:volume}
	\end{figure}

	As all network operations are local and gauge equivariant, networks trained at $L = 8$ can be applied on larger volumes; here we consider $L = 16$, $32$, and $64$. Because the log-weight variance per plaquette is intensive (Sec.~\ref{sm:intensive}), it is constant across all $L$, giving
	\begin{equation}
		\frac{v_L}{v_8} = 1, \qquad v_L = \frac{\mathrm{Var}\,W\big|_{L}}{L^2}.
		\label{sm:eq:volratio}
	\end{equation}
	Across all tested volumes and $T_{\mathrm{gen}} = 256$--$10\,000$, the measured variance ratio $v_L/v_8$ at $t = 1$ stays within standard errors of unity (\Cref{sm:fig:volume}).
	
	\subsection{Log-normal weight model and finite-pool saturation}
	\label{sm:poolsize}
	
	For weights $e^{-W_m}$ across $M$ paths, the empirical normalized effective sample size is
	\begin{equation}
		\widehat{\mathrm{nESS}} = \frac{\hat Z^2}{\hat D}, \qquad
		\hat Z = \frac1M\sum_{m=1}^M e^{-W_m}, \qquad
		\hat D = \frac1M\sum_{m=1}^M e^{-2W_m}.
		\label{sm:eq:nessdef}
	\end{equation}
	Because $W_t$ sums $N_p$ local plaquette terms with decaying spatial correlations (Sec.~\ref{sm:intensive}), the central limit theorem drives $W_t$ toward a Gaussian with mean $\mu_W$ and variance $\sigma_W^2 = \mathrm{Var}\,W_t = N_p v(T,t)$ as $N_p \to \infty$. In that limit, weights are log-normal, giving
	\begin{equation}
		\mathbb{E}_F[e^{-kW_t}] = e^{-k\mu_W + k^2\sigma_W^2/2}, \qquad
		\mathrm{nESS} = \frac{(\mathbb{E}_F[e^{-W_t}])^2}{\mathbb{E}_F[e^{-2W_t}]} = e^{-\sigma_W^2} = e^{-\mathrm{Var}\,W_t} = e^{-N_p v(T,t)}.
		\label{sm:eq:moments}
	\end{equation}
	With intensive $v(T,t)$ [Eq.~\eqref{sm:eq:volratio}], this also fixes the volume dependence of the effective sample size,
	\begin{equation}
		\mathrm{nESS}_L \approx \bigl(\mathrm{nESS}_8\bigr)^{(L/8)^2},
		\label{sm:eq:nessL}
	\end{equation}
	as tested in Fig.~5 of the main text.
	
	\begin{figure}[htbp]
		\centering
		\includegraphics[width=0.48\linewidth]{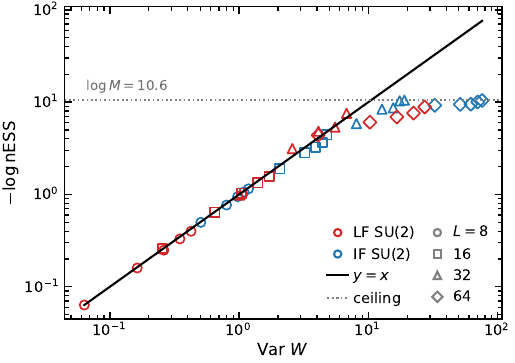}
		\caption{Measured $\mathrm{nESS}$ against the log-normal prediction $-\log\mathrm{nESS} = \mathrm{Var}\,W$ (black line) in SU(2) across five couplings, four volumes (markers, $L = 8$--$64$), and both samplers (LF red, IF blue), with $M = 40\,960$ paths. Dotted line: the finite-pool maximal value of $-\log\mathrm{nESS} = \log M$ ($\mathrm{nESS} = 1/M$) at $M = 40\,960$.}
		\label{sm:fig:essgauss}
	\end{figure}
	
	Eq.~\eqref{sm:eq:moments} is tested in \Cref{sm:fig:essgauss}. For $\mathrm{Var}\,W < 1$, the measured $\mathrm{nESS}$ agrees with $e^{-\mathrm{Var}\,W}$ within $4\%$. Once $\mathrm{Var}\,W$ exceeds $\tfrac12\log M$ and approaches $\log M$, however, finite pools miss the lower tail of $W$ and plateau at the deterministic bound $\mathrm{nESS} \ge 1/M$ (attained when one path carries nearly all the weight). Fig.~5 of the main text exhibits this same saturation as $L$ increases, where for IF at $L = 32$ and $64$ and LF at $L = 64$, $1/\mathrm{nESS}^2$ far exceeds $M = 40\,960$, so the empirical $\mathrm{nESS}$ levels off near the $1/M$ minimum.
	Taken together, these tests confirm the volume-scaling picture of this section: the variance per plaquette $v(T,t)$ is intensive across $L = 8$--$64$ (\Cref{sm:fig:volume}), which produces the exponential drop $\mathrm{nESS} =
		e^{-N_p v(T,t)}$ and the volume law~\eqref{sm:eq:nessL} until the finite sample pool hits the $\mathrm{nESS} \ge 1/M$ bound (\Cref{sm:fig:essgauss}).
	
	\FloatBarrier
	\section{Computational cost of effective paths}
	\label{sm:hours}
	
\begin{figure}[htbp]
		\centering
		\includegraphics[width=0.46\linewidth]{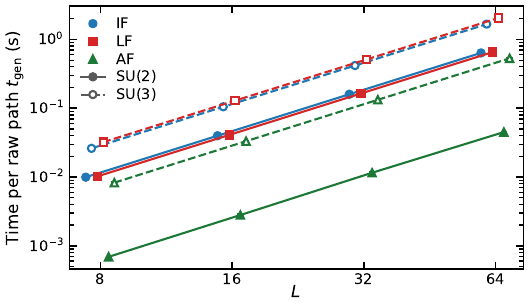}
		\caption{Generation time per raw path $t_{\mathrm{gen}}(L)$ at $T_{\mathrm{gen}} = 1000$ on one NVIDIA RTX 4090 for IF (blue circles), LF (red squares), and AF (green triangles), for SU(2) (filled markers, solid lines) and SU(3) (open markers, dashed lines). Points are slightly shifted in $L$ for clarity. Error bars span three repeated measurements.}
		\label{sm:fig:tau}
	\end{figure}

	In this section, we determine the optimal path length $T^*_{\mathrm{gen}}$ using the wall-clock GPU cost per effective sample, which follows from the effective sample size of Sec.~\ref{sm:poolsize}. We measure the wall-clock generation time $t_{\mathrm{gen}}(L)$ per raw path on a single NVIDIA RTX 4090 GPU. \Cref{sm:fig:tau} shows compute time for SU(2) and SU(3) at $T_{\mathrm{gen}} = T_{\mathrm{train}} = 1000$. For SU(2) (SU(3)), AF and IF take $0.07$ ($0.26$) and $0.97$ ($0.81$) times the generation time of LF across $L = 8$--$64$, with the time per raw path growing linearly with the lattice volume $L^2$.
	
	As $M_{\mathrm{eff}}$ effective samples require $M_{\mathrm{eff}}/\mathrm{nESS}$ raw paths and generation time scales linearly with $T_{\mathrm{gen}}$, the GPU-hours per effective path at coupling $\beta_t$ scale as
	\begin{equation}
		\frac{H}{M_{\mathrm{eff}}} = \frac{\beta_t}{\beta_1}\,\frac{T_{\mathrm{gen}}}{1000}\,\frac{t_{\mathrm{gen}}(L)}{3600\,\mathrm{nESS}},
		\qquad \mathrm{nESS} = e^{-N_p v(T_{\mathrm{gen}},t)},
		\label{sm:eq:hours}
	\end{equation}
	where $\beta_t/\beta_1$ is the fraction of the schedule up to $\beta_t$. At $t = 1$, Eq.~\eqref{sm:eq:hours} gives the path-length scaling of Eq.~(17) of the main text,
	\begin{equation}
		\frac{H}{M_{\mathrm{eff}}} \propto T_{\mathrm{gen}}\,e^{N_p v(T_{\mathrm{gen}})}.
		\label{sm:eq:optlen}
	\end{equation}
	Lower $T_{\mathrm{gen}}$ raises $v$ because of discretization effects and the $e^{N_p v}$ factor dominates, whereas at larger $T_{\mathrm{gen}}$, $v \approx v_\infty$ and the cost grows linearly in $T_{\mathrm{gen}}$, leaving an optimal path length $T^*_{\mathrm{gen}}$ in between.
	
	\begin{figure}[!htbp]
		\centering
		\includegraphics[width=0.85\linewidth]{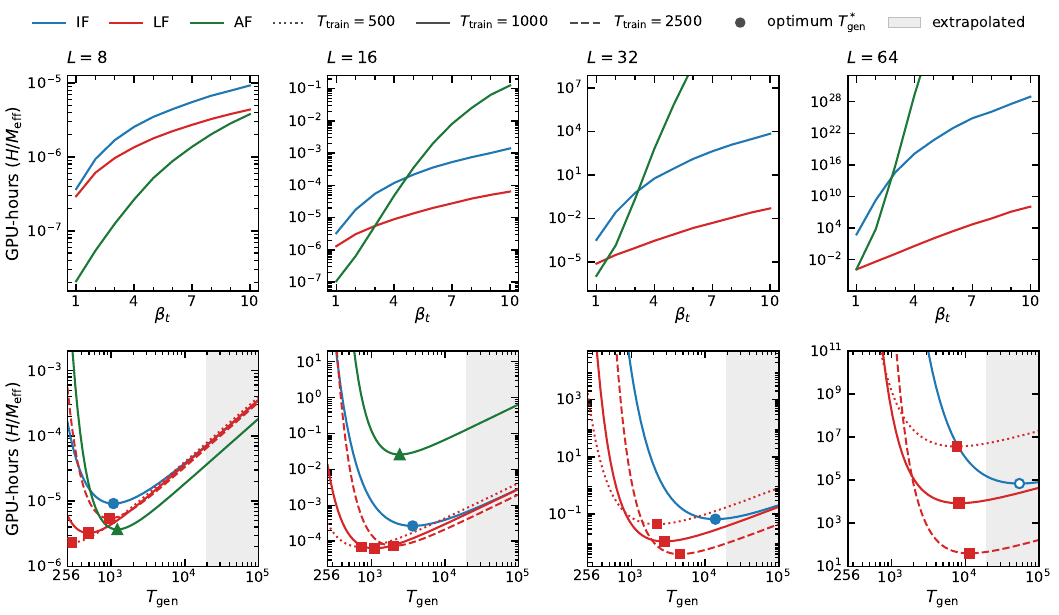}
		\caption{SU(2) GPU-hours per effective path $H/M_{\mathrm{eff}}$ at $\beta_1 = 10$ on one RTX 4090 [Eq.~\eqref{sm:eq:hours}] for $L = 8$--$64$ (columns). Top: against $\beta_t$ at $T_{\mathrm{gen}} = T_{\mathrm{train}} = 1000$ for IF (blue), LF (red), and AF (green) using directly measured $\mathrm{Var}\,W_t$; for $L \ge 32$, AF rises above the capped vertical range ($10^4$ times the IF endpoint). Bottom: at $\beta_1$ against $T_{\mathrm{gen}}$, from the $L = 8$ three-term variance fits for IF, AF ($T_{\mathrm{train}} = 1000$, solid), and LF ($T_{\mathrm{train}} = 500$ dotted, $1000$ solid, and $2500$ dashed, using the same per-step LF timing). Shaded regions ($T_{\mathrm{gen}} > 2\times 10^4$) mark extrapolation beyond the fitted grid, and markers indicate the optimal step count $T^*_{\mathrm{gen}}$ (open circle for IF at $L = 64$, $T^*_{\mathrm{gen}} = 54\,285$). For $L \ge 32$, AF lies above the vertical range ($H^*/M_{\mathrm{eff}} = 1.2\times 10^{11}$ and $1.1\times 10^{59}$~h).}
		\label{sm:fig:hours}
	\end{figure}
	
	\begin{figure}[!htbp]
		\centering
		\includegraphics[width=0.85\linewidth]{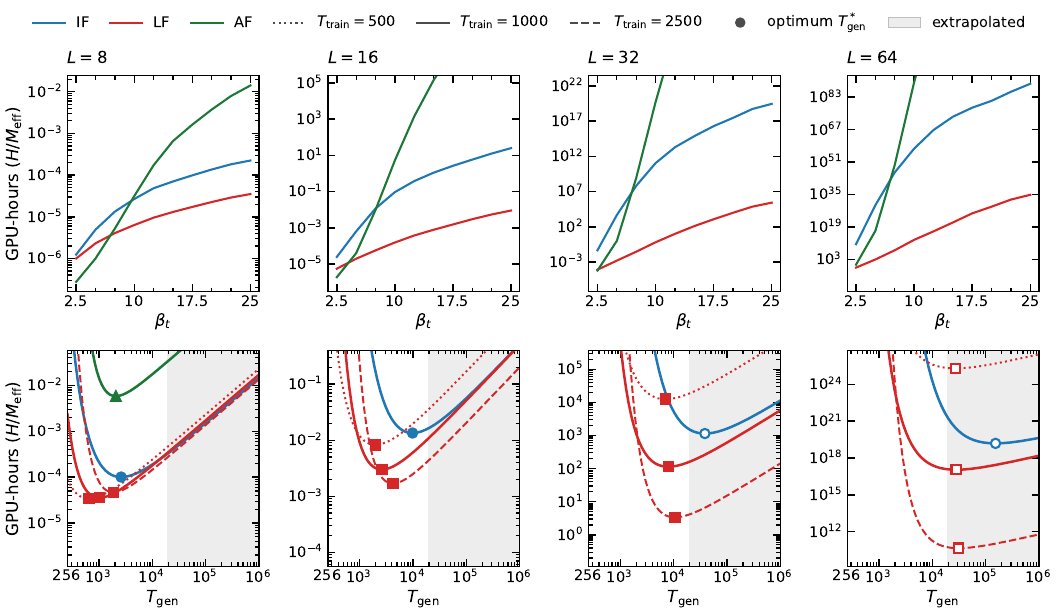}
		\caption{Same as \Cref{sm:fig:hours} for SU(3), $\beta_1 = 25$. For $L \ge 16$, AF lies above the vertical range.}
		\label{sm:fig:hours_su3}
	\end{figure}
	
	In \Cref{sm:fig:hours,sm:fig:hours_su3} we compare the resulting compute cost $H/M_{\mathrm{eff}}$ across $L = 8$--$64$ in SU(2) with $\beta_1 = 10$ and SU(3) with $\beta_1 = 25$, respectively. Top rows show the cost along the schedule against $\beta_t$ at fixed $T_{\mathrm{gen}} = T_{\mathrm{train}} = 1000$. Because AF bypasses the drift network, its lower cost per raw path keeps it cheapest at small volume or weak coupling. At larger $L$ or $\beta_t$, the $N_p = L^2$ exponent amplifies AF's tenfold larger $v_\infty$, making LF orders of magnitude cheaper. Between IF and LF, which share nearly the same $t_{\mathrm{gen}}(L)$, LF achieves better compute efficiency at every $L$ and $\beta_t$ through its lower variance.
	
	Bottom rows of \Cref{sm:fig:hours,sm:fig:hours_su3} show the $T_{\mathrm{gen}}$ dependence at $\beta_1$ and the resulting optima $T^*_{\mathrm{gen}}$. The trend seen for SU(2) in the End Matter of the main text (Fig.~10) is also seen here, in both gauge groups: $T^*_{\mathrm{gen}}$ moves to longer paths as $L$ grows and the advantage of LF over IF and AF increases with the volume.

\FloatBarrier
\end{document}